\documentclass[10pt,journal,compsoc]{IEEEtran}

\ifCLASSOPTIONcompsoc
  \usepackage[nocompress]{cite}
\else
  \usepackage{cite}
\fi

\usepackage[T1]{fontenc}
\usepackage[utf8]{inputenc}
\usepackage{amsmath,amssymb,amsfonts}
\usepackage{graphicx}
\usepackage{booktabs}
\usepackage{multirow}
\usepackage[table]{xcolor}
\usepackage{enumitem}
\usepackage{stfloats}

\usepackage{algorithm}
\usepackage{algpseudocode}
\usepackage{tabularx}
\usepackage[most]{tcolorbox}
\usepackage{placeins}
\definecolor{promptbg}{HTML}{F8FAFC}
\definecolor{promptborder}{HTML}{CBD5E1}
\definecolor{prompttitle}{HTML}{334155}
\definecolor{mutedgray}{HTML}{475569}
\newtcolorbox{promptbox}[1]{
  enhanced,
  colback=promptbg,
  colframe=promptborder,
  colbacktitle=prompttitle,
  coltitle=white,
  fonttitle=\bfseries\small,
  title={#1},
  boxrule=0.6pt,
  arc=2.5pt,
  left=6pt, right=6pt, top=4pt, bottom=4pt,
  toptitle=2.5pt, bottomtitle=2.5pt,
  before skip=5pt, after skip=5pt,
  fontupper=\footnotesize\ttfamily\raggedright
}

\usepackage{hyperref}

\definecolor{privspectint}{RGB}{238,244,250}

\hypersetup{
  pdftitle={PrivSpec: Interpretable Privacy Auditing of Text Obfuscation via Sparse Autoencoders},
  pdfauthor={Zixuan Zhang, Jinxin Zuo, Jinxiang Pang, Yueming Lu, and Fenghua Li},
  colorlinks=true,
  linkcolor=blue!55!black,
  citecolor=blue!55!black,
  urlcolor=blue!55!black
}

\begin{document}

\title{PrivSpec: Interpretable Privacy Auditing of Text Obfuscation via Sparse Autoencoders}

\author{Zixuan Zhang, Jinxin Zuo, Jinxiang Pang, Yueming Lu, and Fenghua Li%
\IEEEcompsocitemizethanks{%
\IEEEcompsocthanksitem Zixuan Zhang, Jinxiang Pang, and Yueming Lu are with the School of Cyberspace Security, Beijing University of Posts and Telecommunications, Beijing 102206, China, and also with the National Engineering Research Center of Disaster Backup and Recovery, Beijing University of Posts and Telecommunications, Beijing 100876, China.\protect\\
E-mail: zhangzixuan@bupt.edu.cn, 2025141031@bupt.cn, ymlu@bupt.edu.cn.
\IEEEcompsocthanksitem Jinxin Zuo and Fenghua Li are with the Institute of Information Engineering and the State Key Laboratory of Cyberspace Security Defense, Chinese Academy of Sciences, Beijing 100085, China. Fenghua Li is also with the School of Cyberspace Security, University of Chinese Academy of Sciences, Beijing 100049, China.\protect\\
E-mail: \{zuojinxin, lfh\}@iie.ac.cn. (Corresponding author: Jinxin Zuo.)
\IEEEcompsocthanksitem Preprint, 2026. Code and evaluation artifacts will be released upon acceptance.}}

\markboth{PREPRINT, 2026}%
{Z. Zhang \MakeLowercase{\textit{et al.}}: PrivSpec: Interpretable Privacy Auditing of Text Obfuscation via Sparse Autoencoders}

\IEEEtitleabstractindextext{%
\begin{abstract}
As large language models (LLMs) advance in contextual reasoning, publicly released unstructured texts containing sensitive information, such as clinical notes, industrial logs, and social media posts, face growing inference-time privacy risks, demanding reliable measurement of text obfuscation efficacy and residual leakage. However, existing auditing methods, including surface matching, black-box LLM judges, and dense representation probes, generalize poorly to unseen obfuscators or open-vocabulary secrets and fail to provide interpretable localization of the semantic concepts or text spans driving exposure. We present \textbf{PrivSpec}, an interpretable privacy auditing framework built on pretrained sparse autoencoders (SAEs) that combines format-aligned counterfactual controls with privacy-specificity weighting to isolate secret-related sparse concepts while suppressing background context and positional sink noise without manual rules. Reusing the same frozen features and weights in a single forward pass, PrivSpec applies unsupervised log-compressed aggregation to jointly output risk scores and annotation-free token-level attribution for compliance review and targeted remediation. Across two independent auditing backbones and multilingual benchmarks, PrivSpec improves open-vocabulary risk ranking by up to 6.5 percentage points in ROC-AUC over regularized dense linear probes and achieves up to 0.947 ROC-AUC under zero-retraining transfer to unseen obfuscators while avoiding the score collapse of supervised probes. Its token-level attribution also improves implicit quasi-identifier localization by 12.8 percentage points over dense projection and guides iterative redaction to reduce attack success rate on compromised texts from 100\% to 35\%--55\%, while its risk scoring attains 80\%--90\% high-risk triage precision under a 10\% review budget.
\end{abstract}

}

\maketitle
\IEEEdisplaynontitleabstractindextext
\IEEEpeerreviewmaketitle
\bstctlcite{IEEEexample:BSTcontrol}

% =============================================================================
\section{Introduction}
\label{sec:intro}

As large language models (LLMs) advance in contextual reasoning, publicly released unstructured texts containing sensitive information, such as clinical notes, industrial logs, and social media posts, face growing inference-time privacy risks~\cite{das2025security}, enabling adversaries to infer personal attributes, medical diagnoses, or proprietary specifications from indirect contextual clues~\cite{staab2024beyond,oh2026spia}. Rule- and entity-based redaction removes explicit identifiers such as names or device IDs, but leaves surrounding clues intact~\cite{mireshghallah2024can,staab2024beyond,oh2026spia,pilan2022tab}. Word-level differential privacy (DP) offers formal guarantees at the cost of fluency and downstream utility~\cite{mattern2022limits,meisenbacher2024dpmlm,meisenbacher2025size}. To balance privacy and utility, recent defenses adopt generative obfuscation, including DP text rewriting~\cite{utpala2023dp,meisenbacher2024dpmlm,meisenbacher2025dpst}, attribute randomization and attacker-feedback anonymization~\cite{staab2025anonymizers,frikha2025incognitext}, utility-preserving LLM de-identification~\cite{rupta2025}, as well as DP synthetic generation and inference-time text protection~\cite{tong2025inferdpt,liu2026rapli,zhao2025controlled,kim2024clinical}. Whichever obfuscator produces a draft, practitioners still lack interpretable, fine-grained auditing methods to quantify residual inference risk and locate the specific phrases driving exposure prior to release.

\begin{figure*}[t]
  \centering
  \includegraphics[width=\textwidth]{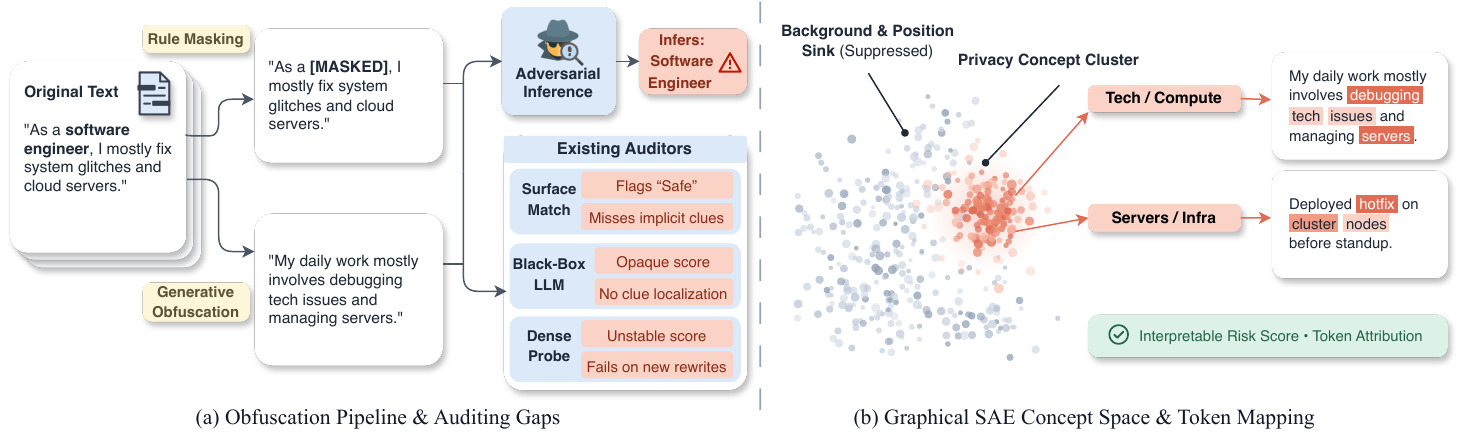}
  \caption{Auditing a draft for occupational clues. (a)~The occupation can still be inferred after explicit terms are removed. (b)~PrivSpec compares activations across the original and counterfactual texts, then uses the selected features to score a draft and highlight potential clues.}
  \label{fig:motivation}
\end{figure*}

Existing auditing paradigms face clear limitations, as illustrated by the occupation example in Fig.~\ref{fig:motivation}a. Keyword and entity matching~\cite{pilan2022tab} detect literal job titles but miss indirect descriptions of daily work. Global sentence embeddings~\cite{reimers2019sentencebert} capture broader semantics, yet dilute short, localized clues across lengthy non-sensitive text. Black-box LLM judges~\cite{zheng2023judging} assess drafts in context, but incur autoregressive decoding overhead, correlate weakly with empirical attack risk, and output an opaque scalar verdict that offers reviewers little guidance on what to redact.

An auditor with access to a local model can instead inspect internal activations via linear probes or difference-in-means estimators~\cite{belinkov2022probing,zou2023representation}. Two practical bottlenecks arise in dense representation space. First, probes fitted to explicit terms on a development set generalize poorly when an unseen obfuscator masks or paraphrases them~\cite{buerger2024truth}, causing severe score collapse under distribution shift. Second, for an open-vocabulary secret with no historical development set, estimating a reliable direction in high-dimensional dense space from a single source document is statistically unstable and entangled with background semantics. By contrast, pretrained sparse autoencoders (SAEs) decompose residual activations into a dictionary of sparse, human-interpretable concept features learned independently of the target document~\cite{bricken2023towards,templeton2024scaling,lieberum2024gemmascope,gao2025scaling,privacyscalpel2025,fereidouni2026monosemantic,zhao2026denoising}. Because pre-release compliance review requires knowing both which drafts carry residual risk and which semantic concepts or text spans trigger an alert, we investigate whether secret-specific SAE features can unify risk ranking and annotation-free clue localization.

We propose \textbf{PrivSpec} (Fig.~\ref{fig:motivation}b), an unsupervised privacy auditing framework built on pretrained SAEs. PrivSpec contrasts the original document against format-aligned counterfactual controls in which only the target attribute takes an alternative value. By weighting features according to both absolute activation drop and relative specificity, PrivSpec isolates privacy-specific concepts while suppressing shared background context and positional sink noise without manual rules. The selected features and weights are frozen before seeing any candidate draft, and a single forward pass produces both an unsupervised log-compressed risk score and token-level salience for review and remediation. Our main contributions are threefold:
\begin{itemize}[leftmargin=*,itemsep=2pt,topsep=3pt]
  \item \textbf{Unsupervised sparse-concept auditing framework.} We formulate PrivSpec over pretrained SAE dictionaries using format-aligned counterfactual contrasting, privacy-specificity weighting, and log-compressed aggregation. Because feature weights are frozen without fitting a classifier to attack outcomes, PrivSpec avoids the cross-obfuscator score collapse of supervised dense probes and handles single-instance open-vocabulary secrets.
  \item \textbf{Concept- and token-level interpretability without span annotations.} Reusing the same frozen features and weights in a single forward pass, PrivSpec provides auditable evidence at two levels. At the concept level, it exposes human-readable semantic triggers and separates high-norm positional sink artifacts from secret-bearing features. At the token level, it localizes implicit quasi-identifiers without span annotations, outperforming dense projection by 12.8 percentage points in token-level ROC-AUC.
  \item \textbf{Attribution-driven pre-release risk control and cross-backbone validation.} We integrate PrivSpec into fixed-budget high-risk triage, exploratory best-of-$k$ candidate selection, and iterative targeted redaction across two independent LLM backbones and multilingual benchmarks. Under a 10\% review budget, PrivSpec attains 80\%--90\% triage precision, lowers expected ASR across tested budgets in candidate selection, and reduces ASR on compromised texts from 100\% to 35\%--55\% through targeted redaction.
\end{itemize}

The remainder of this paper is organized as follows. Section~\ref{sec:problem} defines the threat model, formalizes the auditing tasks, and reviews SAEs. Section~\ref{sec:method} presents the PrivSpec framework and pre-release risk control mechanisms. Section~\ref{sec:eval} reports the experimental setup, empirical findings, and mechanistic ablations. Section~\ref{sec:related} reviews related work, Section~\ref{sec:discussion} discusses limitations, future work, and ethical considerations, and Section~\ref{sec:conclusion} concludes the paper.

% =============================================================================
\section{Problem Formulation and Preliminaries}
\label{sec:problem}

\subsection{Threat Model}
\label{sec:threat}

Following prior work on text anonymization and LLM attribute inference~\cite{pilan2022tab,staab2024beyond,oh2026spia}, let $X$ denote an unstructured source document containing a \textbf{target secret} $S$, which may represent either a personal attribute--value pair of an individual or document subject (e.g., occupation, residence, nationality, or sex) or a domain-confidential entity (e.g., a medical diagnosis or an industrial controller model). Textual carriers of $S$ fall into two categories: \textbf{explicit (direct) identifiers}, which name the secret or individual verbatim (e.g., job titles, personal names, or equipment serials), and \textbf{quasi-identifiers and implicit contextual clues}, which do not reveal $S$ in isolation but enable inference when semantically combined (e.g., clinical biomarkers, industrial bus protocols, domain terminology, or lifestyle details). While text obfuscation aims to remove or generalize both types of clues, our audit focuses on the clues that remain in a proposed release.

We model the text obfuscation and release pipeline as a quadruple $(S, C, X, Y)$~\cite{pilan2022tab,staab2025anonymizers,rupta2025}, where $C$ denotes publicly available background context that is either released alongside the document or known a priori to the adversary, and $Y = \mathcal{P}(X)$ is the obfuscated text produced by an external obfuscator $\mathcal{P}$. Consistent with LLM privacy inference threat models~\cite{staab2024beyond,oh2026spia}, we consider a passive external inference adversary $\mathcal{A}$ equipped with semantic understanding and cross-sentence reasoning. As illustrated in Fig.~\ref{fig:motivation}a, even when explicit identifiers are removed, $\mathcal{A}$ can infer $S$ from residual context. Formally, $\mathcal{A}$ does not interfere with $\mathcal{P}$; observing only $C$, $Y$, and a finite candidate set $\Omega$ comprising $S$ and distractors, $\mathcal{A}$ outputs a posterior probability $P_{\mathcal{A}}(S \mid C, Y; \Omega)$ and predicts the highest-probability candidate $\mathcal{A}(C, Y; \Omega)$. To isolate the leakage attributable to releasing $Y$ from prior guessing enabled by $C$ alone, we evaluate a context-only baseline adversary that observes $(C, \Omega)$ without $Y$, defining the benchmark-level attack success gain of $Y$ as
\begin{equation}
  \Delta_{\mathcal{A}}(Y) = \Pr\bigl[\mathcal{A}(C, Y; \Omega){=}S\bigr] - \Pr\bigl[\mathcal{A}(C; \Omega){=}S\bigr].
\end{equation}
We use $\Delta_{\mathcal{A}}(Y)$ to verify that releasing $Y$ introduces substantial leakage beyond the public-context prior, whereas the auditing tasks below directly quantify post-release attack recoverability ($P_{\mathcal{A}}(S \mid C, Y; \Omega)$ and binary inference hits).

On the auditing side, following post-de-identification auditing~\cite{duong2026interface} and activation-based representation probing~\cite{belinkov2022probing,zou2023representation}, the auditor operates locally within the data holder's trusted environment prior to release. The auditor has access to the original text $X$, the target secret $S$, and the internal activations of a local open-weights auditing LLM. In particular, the auditor remains strictly black-box with respect to the external obfuscator $\mathcal{P}$, having no knowledge of its rules, prompts, or parameters. At scoring time, PrivSpec uses frozen reference statistics and does not read or query $\Omega$. This restriction does not imply independent sampling of controls and distractors. In Track~B and SPIA, they share a domain-specific value pool (Section~\ref{sec:setup} and Appendix~A).

\subsection{Problem Formulation}
\label{sec:formulation}

Given an obfuscated text $Y = \mathcal{P}(X)$, our interpretable auditing framework addresses two core measurement tasks, namely risk ranking and token-level leakage attribution, to drive pre-release risk control. For \emph{risk ranking}, we seek a real-valued scoring function $s(Y) \in \mathbb{R}$ that preserves monotonic alignment with empirical attack recoverability across both unseen obfuscators and open-vocabulary instance-level settings, such that $P_{\mathcal{A}}(S \mid C, Y_1; \Omega) > P_{\mathcal{A}}(S \mid C, Y_2; \Omega)$ implies $s(Y_1) > s(Y_2)$ with high probability. For \emph{token-level leakage attribution}, following fine-grained quasi-identifier localization~\cite{pilan2022tab} and implicit contextual leakage evaluation~\cite{oh2026spia}, the auditor outputs non-negative token-wise salience scores $a(1), \dots, a(T) \in \mathbb{R}_{\ge 0}$ over the $T$ valid content tokens of $Y$, highlighting potential clues without using span labels for scoring to assist manual review and iterative targeted redaction.

We evaluate two uses of the ranking. In \emph{fixed-budget triage}, the auditor flags the $\lfloor qN\rfloor$ highest-scoring items in a queue of size $N$ for a review budget $q \in (0,1)$. In \emph{best-of-$k$ selection}, we draw $k$ of the $M$ rewrites of a source uniformly without replacement and select the lowest-scoring draft. We measure the attack success rate (ASR) as $k$ increases.

\subsection{Sparse Autoencoders}
\label{sec:sae}

Individual model activations can respond to several unrelated concepts~\cite{bricken2023towards,templeton2024scaling}. An SAE maps each token representation into a larger dictionary, activating a small subset of its features. For any input text $Z$, let $H_\ell(Z) \in \mathbb{R}^{T \times d_{\mathrm{model}}}$ denote the sequence of residual activations extracted from layer $\ell$ of the auditing LLM after removing the beginning-of-sequence (BOS) token. Taking a JumpReLU SAE~\cite{rajamanoharan2024jumping,lieberum2024gemmascope} as a concrete instantiation, the encoder applies an affine projection followed by learnable threshold gating at each token position, producing a non-negative sparse activation matrix of width $d_{\mathrm{sae}} \gg d_{\mathrm{model}}$:
\begin{equation}
  F_\ell(Z) = \mathrm{SAE}_\ell^{\mathrm{enc}}\!\bigl(H_\ell(Z)\bigr) \in \mathbb{R}_{\ge 0}^{T \times d_{\mathrm{sae}}},
\end{equation}
where $F_{\ell,t,i}(Z)$ denotes the activation of sparse concept feature $i$ at content token $t \in \{1,\dots,T\}$. On the decoding side, sparse activations linearly reconstruct the residual stream via a dictionary matrix; reconstruction fidelity and activation sparsity are typically quantified by the fraction of variance unexplained (FVU) and mean active feature count per token (L0), respectively.

Building on SAE-based attribute localization and privacy feature analysis~\cite{huang2024ravel,privacyscalpel2025}, for a given secret $S$, we define \textbf{privacy-specific features} as the subset of pretrained dictionary features that activate strongly on texts containing explicit or implicit clues of $S$, yet remain weakly active on contextually matched texts where $S$ is substituted. In contrast, features driven by document genre, shared background context, or fixed token positions constitute background and positional sink noise. We keep the pretrained dictionary fixed and select features separately for each reference set.

% =============================================================================
\section{PrivSpec Framework Design}
\label{sec:method}

\subsection{Framework Overview}
\label{sec:overview}

\begin{figure*}[t]
  \centering
  \includegraphics[width=\textwidth]{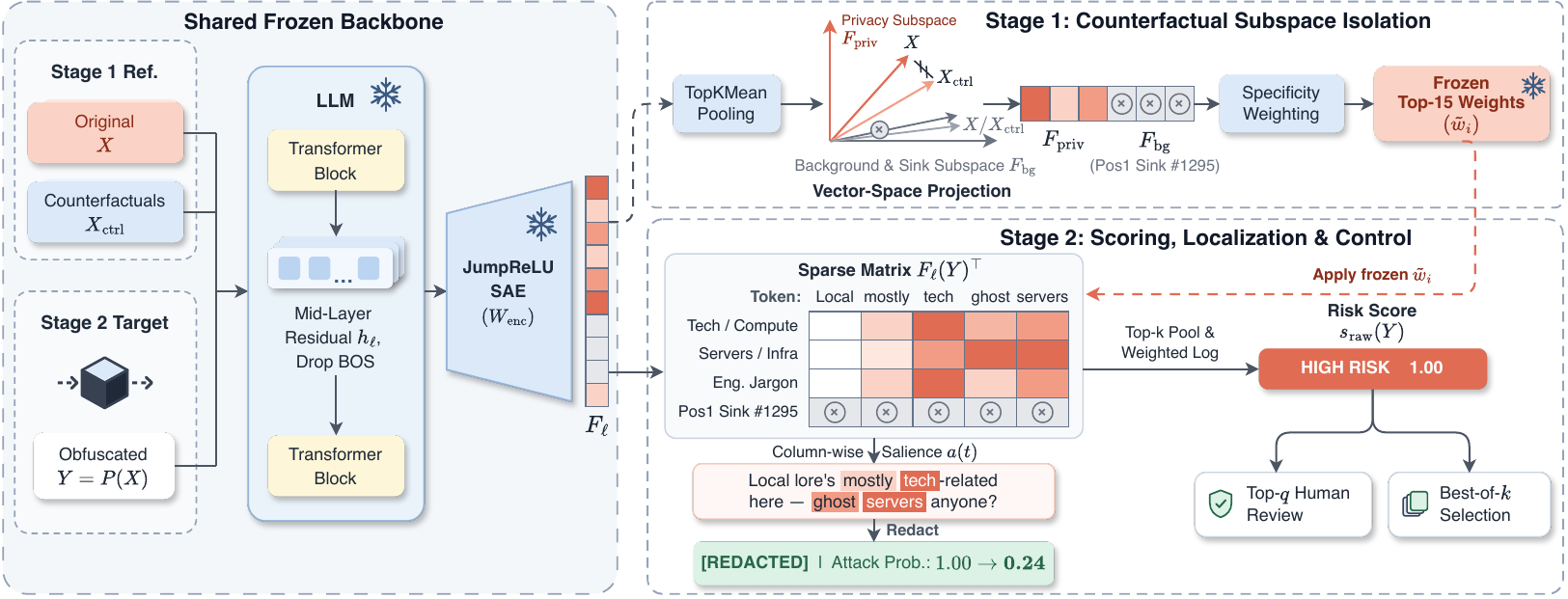}
  \caption{The two-stage \textbf{PrivSpec} auditing framework, illustrated for \textit{software engineer}. \textbf{Left:} A shared frozen backbone extracts sparse activations $F_\ell$ via an auditing LLM and a JumpReLU SAE. \textbf{Top right (Stage~1):} Counterfactual contrasting ($X$ vs.\ $X_{\mathrm{ctrl}}$) and specificity weighting suppress positional sink noise (\texttt{\#1295}) and freeze the Top-15 privacy feature weights $\tilde{w}_i$. \textbf{Bottom right (Stage~2):} Applying the frozen weights to the transposed activation matrix $F_\ell(Y)^\top$ (features as rows, tokens as columns) jointly yields the risk score $s_{\mathrm{raw}}(Y)$ and token-wise salience $a(t)$ to support human review triage, best-of-$k$ selection, and targeted redaction (reducing attack probability from $1.00$ to $0.24$ after one round).}
  \label{fig:framework}
\end{figure*}

PrivSpec separates feature selection from candidate scoring (Fig.~\ref{fig:framework}). Stage~1 uses the reference originals and their counterfactual controls to select SAE features, assign weights, and estimate reference scores. These quantities remain fixed across rewrites of the same source.

In Stage~2, one forward pass of the local auditing model and SAE yields both a document score and token-level salience values for each draft. This step requires no autoregressive decoding or backpropagation.

\subsection{Counterfactual Controls and Top-\texorpdfstring{$k$}{k} Mean Pooling}
\label{sec:cf_pool}

A feature that activates strongly on the original $X$ may reflect the document genre or syntax rather than the secret $S$. To estimate its baseline, we construct $m \ge 1$ counterfactual controls $X_{\mathrm{ctrl}}$ that describe alternative values of the target attribute. The controls serve as negative references in Stage~1 and are distinct from candidate releases $Y$. For domain-level auditing, we substitute entities of the same category in a development set. For individual sources, an LLM rewrites clues related to $S$ while trying to preserve syntax, tone, and length (Appendix~C, Prompts~4--5). A rewrite can miss a clue or change an unrelated phrase. Averaging multiple controls may reduce sensitivity to individual edits, but this protection is unavailable when $m{=}1$.

Following the shared frozen backbone on the left of Fig.~\ref{fig:framework}, we adhere strictly to the residual hook point and layer-normalization conventions used during SAE pretraining to extract sparse activations $F_\ell$, and discard the beginning-of-sequence (BOS) token to prevent attention-sink norm spikes from distorting downstream statistics~\cite{xiao2024streaming}. In addition, privacy clues in real-world text are typically sparse and localized; for instance, two or three protocol abbreviations in a lengthy industrial log may suffice to reveal a controller model. Standard mean pooling across the full sequence dilutes such localized peaks in non-sensitive text and can even cause shorter obfuscated texts to score higher than longer originals. PrivSpec therefore applies Top-$k$ mean pooling to every sparse feature $i$ of any input $Z \in \{X, X_{\mathrm{ctrl}}, Y\}$ in both stages:
\begin{equation}
  \bar{f}_i(Z) = \frac{1}{k_Z} \sum_{t \in \mathcal{T}_{k_Z}(i,\, Z)} F_{\ell,t,i}(Z),
\end{equation}
where $T_Z$ is the number of content tokens, $k_Z=\min(k,T_Z)$, and $\mathcal{T}_{k_Z}(i,Z)$ contains the indices of the $k_Z$ largest activations of feature $i$ in $Z$. With the default $k{=}3$, pooling averages up to three peaks, reducing dilution by unrelated text and sensitivity to a single outlier.

\subsection{Privacy Feature Selection and Specificity Weighting}
\label{sec:selection}

In Stage~1 (Fig.~\ref{fig:framework}, top right), we compute the mean pooled activations $\mu_{X,i}$ and $\mu_{\mathrm{ctrl},i}$ over the reference originals and counterfactual controls, yielding the net activation difference $\Delta_i = \mu_{X,i} - \mu_{\mathrm{ctrl},i}$. Relying on $\Delta_i$ alone, however, is inadequate in mid-layer Transformer representations: a small number of \emph{positional sink features}~\cite{sun2024massive} exhibit massive activations, often exceeding $10^3$, at fixed positions such as the first content token. Even a sub-$1\%$ perturbation between $X$ and $X_{\mathrm{ctrl}}$ produces an absolute difference large enough to overwhelm genuine, moderately active privacy features.

To suppress such high-baseline noise without hard-coding token positions or feature indices, PrivSpec introduces the \emph{specificity ratio} measuring relative net gain:
\begin{equation}
  \mathrm{Spec}_i = \frac{\Delta_i}{\mu_{X,i} + \mu_{\mathrm{ctrl},i} + \epsilon},
\end{equation}
where $\epsilon = 10^{-6}$ prevents division by zero. Positional sinks and generic context features maintain high baselines on both $X$ and $X_{\mathrm{ctrl}}$, driving $\mathrm{Spec}_i$ close to zero, whereas privacy-specific features that activate selectively in the presence of $S$ exhibit high $\mathrm{Spec}_i$. PrivSpec thus partitions the SAE dictionary into a candidate privacy subspace $\mathcal{F}_{\mathrm{priv}}$ and a background-suppressed subspace $\mathcal{F}_{\mathrm{bg}}$. A feature enters $\mathcal{F}_{\mathrm{priv}}$ if and only if $\Delta_i$ meets or exceeds an adaptive robust threshold $\tau_{\mathrm{priv}}$ estimated over active features, $\mathrm{Spec}_i \ge 0.3$, and $\mu_{X,i} \ge 0.5$ (complete thresholding rules appear in Appendix~A and Algorithm~S1). We set the robust threshold multiplier to $z{=}3.0$. At $\tau_{\mathrm{spec}}=0.3$, the condition $\mathrm{Spec}_i\ge\tau_{\mathrm{spec}}$ is equivalent to $7\mu_{X,i}\ge 13\mu_{\mathrm{ctrl},i}+3\epsilon$. The minimum activation of $0.5$ follows from the default difference floor $\tau_{\min}{=}0.5$ and nonnegative control activations.

Each selected feature is then assigned a privacy-specificity weight $w_i = \Delta_i \cdot \mathrm{Spec}_i$. Consider Layer~20 of Gemma-2-9B as a concrete example (Appendix Table~S6): the positional sink feature \texttt{\#1295} averages $414.1$ on $X$ and $409.3$ on $X_{\mathrm{ctrl}}$, yet its specificity is only about $0.006$, placing it in $\mathcal{F}_{\mathrm{bg}}$. Conversely, the occupation-related feature \texttt{\#12702} (triggered by \texttt{servers}) averages $17.8$ on $X$ versus $0.0$ on $X_{\mathrm{ctrl}}$, attaining $\mathrm{Spec}_i = 1.0$ and receiving high weight. Proposition~S1 in Appendix~B bounds $w_i$ between one and two times the squared difference of the square roots of the smoothed activations. For a fixed $\Delta_i$, a higher control baseline reduces the weight.

\subsection{Risk Scoring and Token-Level Leakage Attribution}
\label{sec:scoring}

We rank the selected features by $w_i$, retain at most $K$ of them in $\mathcal{F}_K$ (default $K{=}15$), and normalize their weights $\tilde{w}_i$ to sum to one. Algorithm~S1 specifies the fallback for an empty selection. In Stage~2 (Fig.~\ref{fig:framework}, bottom right), PrivSpec computes the pooled activations $\bar{f}_i(Y)$ of the candidate $Y$ and aggregates them as follows.
\begin{equation}
  \mathrm{PRS}_\ell(Y) = \sum_{i \in \mathcal{F}_K} \tilde{w}_i \cdot \log\!\bigl(1 + \bar{f}_i(Y)\bigr).
\end{equation}
The logarithm dampens large activation peaks, reducing the influence of a single highly active feature.

Because raw $\mathrm{PRS}_\ell$ scales vary across secrets and network layers, PrivSpec linearly rescales scores against the frozen Stage~1 reference means $\bar{s}_{X}$ (originals) and $\bar{s}_{\mathrm{ctrl}}$ (controls), producing the reference-normalized risk score $s_{\mathrm{raw}}^{(\ell)}(Y) = (\mathrm{PRS}_\ell(Y) - \bar{s}_{\mathrm{ctrl}}) / \max(\bar{s}_{X} - \bar{s}_{\mathrm{ctrl}},\, \epsilon)$. Reference endpoints are frozen globally on the development set for domain auditing and per source document for open-vocabulary instance-level auditing (see Appendix~A for the bounded display score $p_{\mathrm{norm}}$). This normalization aligns residual risk onto a comparable scale across documents and layers, directly supporting cross-sample ranking and global triage. To avoid boundary ties introduced by clipping, all ranking evaluations and pre-release risk controls operate directly on unclipped $s_{\mathrm{raw}}$. We also consider a two-layer score fusion variant, \textbf{PrivSpec Fuse (20+31)}, which averages the unclipped normalized scores of L20 and L31. We use \textbf{PrivSpec L20} as the default Gemma configuration for ranking, token attribution, and candidate selection. We also report L31 and Fuse~(20+31) to compare layers.

We use the same frozen weights to assign each content token $t$ a salience score within the same forward pass.
\begin{equation}
  a(t) = \sum_{i \in \mathcal{F}_K} \tilde{w}_i \cdot \log\!\bigl(1 + F_{\ell,t,i}(Y)\bigr).
\end{equation}
The logarithm and Top-$k$ pooling make $a(t)$ a salience measure rather than an additive decomposition of $\mathrm{PRS}_\ell(Y)$. We group adjacent high-salience tokens into non-overlapping spans for review or redaction. Their scores alone do not establish which clues an attacker used.

\subsection{Measurement-Driven Pre-Release Risk Control}
\label{sec:control}

Using the unclipped risk score $s_{\mathrm{raw}}(Y)$ and token-wise salience $a(t)$ produced in Stage~2, PrivSpec directly supports two pre-release risk control operations (Fig.~\ref{fig:framework}, bottom right).

\medskip\noindent\textbf{Fixed-Budget High-Risk Triage and Assisted Review.}
For a review budget $q$, we flag the $\lfloor qN \rfloor$ items with the highest $s_{\mathrm{raw}}(Y)$ and evaluate ASR on the remaining items. We also highlight spans with high $a(t)$ for review. In a draft queue, each item is one candidate text. In SPIA, it is a subject--attribute pair in one version of a document, so a document can contribute several items.

\medskip\noindent\textbf{Best-of-$k$ Candidate Selection.}
For each source, we consider a pool of $M$ stochastic rewrites from the same obfuscator. PrivSpec scores a subset of $k\le M$ candidates and selects the one with the lowest $s_{\mathrm{raw}}(Y)$. We compute expected ASR over all subsets of size $k$, averaging over ties at the minimum (Section~\ref{sec:setup} and Appendix~B, Proposition~S2).

% =============================================================================
\section{Experimental Evaluation}
\label{sec:eval}

\begin{table*}[tb]
\centering
\rmfamily\footnotesize
\renewcommand{\arraystretch}{1.15}
\setlength{\tabcolsep}{5.5pt}
\caption{Open-vocabulary, instance-level auditing performance on SynthPAI Track~B-150 ($n{=}300$). Ranking metrics and pairwise ordering accuracy on discordant Mild/Strong draft pairs from the same source (Within-Src PW, $D{=}67$, ties scored as 0) are computed on unclipped $s_{\mathrm{raw}}$; MSE is evaluated against $P_{\mathcal{A}}$ after clipping scores to $[0,1]$. $\dagger$ denotes statistically significant gains over L2-Reg LinProbe ($p{<}0.02$) and Random SAE ($p{<}0.0004$) under 150-cluster paired bootstrap testing. Best results are in \textbf{bold}, and second-best are \underline{underlined}, excluding the constant reference.}
\label{tab:synthpai_track_b}
\begin{tabular}{lccccc}
\toprule
\textbf{Method} & \textbf{ROC-AUC ($s_{\mathrm{raw}}$) $\uparrow$} & \textbf{PR-AUC $\uparrow$} & \textbf{Spearman $\rho$ $\uparrow$} & \textbf{Within-Src PW $\uparrow$} & \textbf{MSE vs.\ $P_{\mathcal{A}}$ $\downarrow$} \\
\midrule
Weak String Match & 0.5686 & 0.6379 & 0.1922 & -- & \underline{0.2154} \\
Medium Cosine (L41) & 0.6492 & 0.6946 & 0.3504 & -- & 0.3358 \\
LLM-as-a-Judge (Qwen-7B) & 0.6426 & 0.6395 & 0.2338 & 46.3\% & 0.2458 \\
Random SAE 16k (L20, width-matched) & 0.5556 & 0.5703 & 0.0792 & 26.9\% & 0.4182 \\
Dense DiffMean Matched (L20, top-$k$) & 0.6424 & 0.6281 & 0.2984 & \textbf{74.6\%} & 0.2659 \\
AxBench DiffMean (L20, top-$k$) & 0.6810 & 0.7001 & 0.3825 & 64.2\% & 0.2202 \\
L2-Reg LinProbe ($C{=}0.01$, L20 mean) & 0.6903 & 0.6920 & 0.3853 & \underline{71.6\%} & \textbf{0.2079} \\
L2-Reg LinProbe ($C{=}0.01$, L31 top-$k$) & 0.6433 & 0.6307 & 0.3088 & 65.7\% & 0.2423 \\
Dense Coord PrivSpec $|h|$ (L20) & 0.7252 & 0.7465 & 0.4172 & 70.2\% & 0.2161 \\
\midrule
\rowcolor{privspectint} PrivSpec L20 (Default) & 0.7486 & 0.7834 & \textbf{0.4946} & \underline{71.6\%} & 0.2184 \\
\rowcolor{privspectint} PrivSpec L31 (Lexical) & \textbf{0.7572} & \underline{0.7873} & 0.4836 & 67.2\% & 0.2251 \\
\rowcolor{privspectint} PrivSpec Fuse (20+31)$^{\dagger}$ & \underline{0.7555} & \textbf{0.7942} & \underline{0.4894} & 68.7\% & 0.2161 \\
\midrule
\textit{Reference: Constant 0.5 Predictor} & 0.5000 & -- & -- & -- & 0.2012 \\
\bottomrule
\end{tabular}
\end{table*}

\begin{table*}[tb]
\centering
\rmfamily\footnotesize
\renewcommand{\arraystretch}{1.15}
\setlength{\tabcolsep}{4.5pt}
\caption{Zero-retraining transfer across unseen obfuscators on the Chinese IIoT and Medical benchmarks. Except for LLM-as-a-Judge and Medical Medium Cosine (sample-level bootstrap), all entries report 50-source clustered 95\% CIs; the Constant 0.5 Predictor yields an MSE of $0.2338$ on IIoT. Best results are in \textbf{bold}, and second-best are \underline{underlined}.}
\label{tab:domain_ood}
\begin{tabular}{lcccccc}
\toprule
& \multicolumn{3}{c}{\textbf{IIoT OOD ($n{=}150$, Qwen-7B)}} & \multicolumn{3}{c}{\textbf{Medical OOD ($n{=}200$, Decoupled Yi-9B)}} \\
\cmidrule(lr){2-4}\cmidrule(lr){5-7}
\textbf{Method} & \textbf{AUC [95\% CI] $\uparrow$} & \textbf{$\rho$ $\uparrow$} & \textbf{MSE vs.\ $P_{\mathcal{A}}$ $\downarrow$} & \textbf{AUC [95\% CI] $\uparrow$} & \textbf{$\rho$ $\uparrow$} & \textbf{MSE vs.\ $P_{\mathcal{A}}$ $\downarrow$} \\
\midrule
Weak String Match & 0.5700 [0.459, 0.681] & 0.2453 & \underline{0.3355} & 0.5624 [0.497, 0.635] & 0.2190 & 0.5532 \\
Medium Cosine (L41) & 0.8629 [0.806, 0.915] & 0.5702 & 0.7318 & 0.7119 [0.676, 0.747] & 0.5241 & 0.6057 \\
LLM-as-a-Judge (Qwen-7B) & 0.5948 [0.491, 0.698] & 0.2330 & \textbf{0.2330} & 0.7942 [0.749, 0.836] & 0.1926 & 0.2555 \\
AxBench DiffMean (L20, top-$k$) & 0.8150 [0.748, 0.881] & 0.4751 & 0.5268 & 0.6817 [0.584, 0.774] & 0.4696 & 0.2926 \\
AxBench DiffMean (L31, mean) & 0.9106 [0.868, 0.950] & \underline{0.6499} & 0.6802 & 0.9047 [0.855, 0.949] & \textbf{0.6494} & \textbf{0.2167} \\
Tuned LinProbe (L20, top-$k$) & 0.8636 [0.800, 0.919] & 0.5476 & 0.7316 & 0.8585 [0.808, 0.906] & 0.6338 & 0.6464 \\
Tuned LinProbe (L31, top-$k$) & 0.8972 [0.845, 0.945] & 0.5540 & 0.7281 & 0.8764 [0.827, 0.922] & \underline{0.6374} & 0.4605 \\
\midrule
\rowcolor{privspectint} PrivSpec L20 (Default) & \textbf{0.9397} [0.907, 0.971] & \textbf{0.6971} & 0.4300 & 0.9148 [0.883, 0.944] & 0.6137 & \underline{0.2409} \\
\rowcolor{privspectint} PrivSpec L31 (Lexical) & 0.8517 [0.787, 0.915] & 0.4799 & 0.3855 & \textbf{0.9474} [0.918, 0.972] & 0.4847 & 0.2772 \\
\rowcolor{privspectint} PrivSpec Fuse (20+31) & \underline{0.9282} [0.884, 0.967] & 0.6355 & 0.3995 & \underline{0.9306} [0.899, 0.958] & 0.5489 & 0.2555 \\
\bottomrule
\end{tabular}
\end{table*}

\subsection{Experimental Setup}
\label{sec:setup}

Our evaluation addresses four research questions. \textbf{RQ1} examines open-vocabulary single-instance ranking and zero-retraining generalization across unseen obfuscators. \textbf{RQ2} assesses decision utility in fixed-budget high-risk triage and best-of-$k$ candidate selection. \textbf{RQ3} evaluates annotation-free token-level attribution, iterative targeted redaction, and external validity on real-world legal rulings. \textbf{RQ4} analyzes layer specialization, positional sink suppression, hyperparameter sensitivity, and runtime overhead.

\medskip\noindent\textbf{Benchmarks and Datasets.}
We evaluate PrivSpec across three public English benchmarks and one newly constructed Chinese benchmark (full sampling and construction details are provided in Appendix~A):
\begin{itemize}[leftmargin=*,itemsep=1.5pt,topsep=2pt]
  \item \textbf{SynthPAI}~\cite{yukhymenko2024synthpai,staab2024beyond}: Open-vocabulary Track~B-150 comprises 150 comments (149 unique open secrets), each processed with Mild and Strong obfuscation to yield 300 texts ($m{=}3$, prior $0.1467$). For the multi-candidate stress test, we select 60 of the 102 sources for which the evaluation attacker recovered the target from the Mild draft and generate $M{=}8$ new Mild drafts per source (480 texts). Closed-attribute Track~A includes 240 anonymized comments spanning \texttt{sex}, \texttt{education}, and \texttt{income\_level}.
  \item \textbf{Chinese Cross-Obfuscator Benchmark (Ours)}: To test the cross-lingual transfer of English-pretrained SAEs and generalization to unseen obfuscators, we follow synthetic privacy evaluation paradigms~\cite{yukhymenko2024synthpai,kim2024clinical,zhao2025controlled} and construct 100 format-aligned clusters each for industrial controller models and medical diagnoses (50 dev / 50 test). At test time, auditors transfer without retraining to unseen obfuscators, including regex masking~\cite{pilan2022tab}, single-pass utility-preserving rewriting~\cite{rupta2025}, iterative adversarial anonymization~\cite{staab2025anonymizers}, and (for Medical) multi-round strong de-identification, yielding 150 IIoT and 200 Medical texts. We additionally construct a 300-text controlled-obfuscation diagnostic subset from the test clusters for the mechanistic ablations in Section~\ref{sec:eval_mech}.
  \item \textbf{TAB-50}~\cite{pilan2022tab}: Fifty independent paragraphs sampled from European Court of Human Rights (ECHR) rulings, paired with $m{=}3$ counterfactual controls generated without human labels for token-level quasi-identifier localization.
  \item \textbf{SPIA}~\cite{oh2026spia}: We evaluate 55 SPIA-TAB rulings (52 disjoint from TAB-50 and three with overlapping case IDs) in a post hoc analysis covering all five open non-\texttt{SEX} attributes (151 subject--attribute instances, $m{=}1$), processed via entity masking and LLM rewriting into 110 documents and 302 evaluation instances (prior $0.2848$).
\end{itemize}
For Track~B-150 and SPIA, counterfactual substitutes are drawn from domain attribute pools shared with $\Omega$; all counterfactual auditors receive identical control texts. Open vocabulary refers to the possible target values across sources. The evaluation attacker chooses among six options for each of these items.

\medskip\noindent\textbf{Baselines.}
We evaluate single-text auditors that do not query $\Omega$ at scoring time, together with diagnostic controls and candidate-aware comparators. Surface and black-box baselines include lexical matching (Weak String Match)~\cite{pilan2022tab}, last-layer cosine similarity on the same backbone (Medium Cosine, L41)~\cite{reimers2019sentencebert}, and LLM-as-a-Judge~\cite{zheng2023judging}. Dense representation probes include difference-in-means (AxBench DiffMean)~\cite{zou2023representation,wu2025axbench} and tuned supervised linear probes (Tuned/L2-Reg LinProbe)~\cite{belinkov2022probing,wu2025axbench}. Controlled attribution and decision references include pooling-matched Dense DiffMean Matched, raw-residual-coordinate Dense Coord PrivSpec $|h|$ (abbreviated Dense Coord $|h|$), width-matched Random SAE, a Constant 0.5 Predictor MSE reference, an $\Omega$-aware Proxy Attacker~\cite{staab2024beyond}, and a hindsight oracle for candidate selection.

\begin{table*}[tb]
\centering
\rmfamily\footnotesize
\renewcommand{\arraystretch}{1.15}
\setlength{\tabcolsep}{4.5pt}
\caption{Pre-release risk control on SynthPAI Track~B-150, comparing strict utility-gated switching (utility $\ge 4.0$, semantic similarity $\ge 0.75$) and fixed-budget high-risk triage. Sel.\ ASR and Util.\ denote post-selection ASR and blind utility (1--5 scale), respectively. Released ASR is computed on unflagged drafts. Ties at triage cutoffs are averaged. Among $\Omega$-free auditors, best results are in \textbf{bold} and second-best are \underline{underlined}.}
\label{tab:decision_triage}
\begin{tabular}{lccccccc}
\toprule
& \multicolumn{2}{c}{\textbf{Utility-Gated ($n{=}150$)}} & \multicolumn{2}{c}{\textbf{Top-10\% (30/300)}} & \multicolumn{2}{c}{\textbf{Top-20\% (60/300)}} & \\
\cmidrule(lr){2-3} \cmidrule(lr){4-5} \cmidrule(lr){6-7}
\textbf{Auditor / Policy} & \textbf{Sel.\ ASR $\downarrow$} & \textbf{Util.\ (1--5)} & \textbf{Prec.\ (\%) $\uparrow$} & \textbf{Rel.\ ASR $\downarrow$} & \textbf{Prec.\ (\%) $\uparrow$} & \textbf{Rel.\ ASR $\downarrow$} & \textbf{Needs $\Omega$?} \\
\midrule
\multicolumn{8}{l}{\textit{Oracle Reference, Fixed Policies \& Candidate-Aware Comparator}} \\
Oracle (Hindsight Reference) & 0.3933 & 4.27 & 100.0 & 0.5000 & 100.0 & 0.4375 & Yes \\
Always Strong (Gate-Fallback) & 0.4733 & 4.13 & -- & -- & -- & -- & No \\
Random Selection / Triage & 0.5767 & 4.29 & 55.0 & 0.5500 & 55.0 & 0.5500 & No \\
Proxy Attacker (Comparator, Qwen-7B) & 0.4900 & 4.23 & 96.1 & 0.5043 & 96.0 & 0.4474 & Yes \\
\midrule
\multicolumn{8}{l}{\textit{$\Omega$-Free Auditors (Ranked in Bold / Underline)}} \\
LLM-as-a-Judge (Qwen-7B) & 0.5033 & 4.22 & 70.6 & 0.5327 & 75.7 & 0.4982 & No \\
L2-Reg LinProbe ($C{=}0.01$, L20) & \underline{0.4800} & 4.19 & 76.7 & 0.5259 & 78.3 & 0.4917 & No \\
Dense DiffMean Matched (L20) & 0.4833 & 4.19 & 40.0 & 0.5667 & 58.3 & 0.5417 & No \\
Dense Coord PrivSpec $|h|$ (L20) & \textbf{0.4767} & 4.19 & 80.0 & 0.5222 & \underline{81.7} & \underline{0.4833} & No \\
\midrule
\rowcolor{privspectint} PrivSpec L20 (Default) & \underline{0.4800} & 4.16 & \textbf{90.0} & \textbf{0.5111} & \textbf{86.7} & \textbf{0.4708} & No \\
\rowcolor{privspectint} PrivSpec L31 (Lexical) & 0.5000 & 4.16 & \textbf{90.0} & \textbf{0.5111} & \textbf{86.7} & \textbf{0.4708} & No \\
\rowcolor{privspectint} PrivSpec Fuse (20+31) & 0.4933 & 4.15 & \underline{86.7} & \underline{0.5148} & \textbf{86.7} & \textbf{0.4708} & No \\
\bottomrule
\end{tabular}
\end{table*}

\begin{table*}[tb]
\centering
\rmfamily\footnotesize
\renewcommand{\arraystretch}{1.15}
\setlength{\tabcolsep}{4pt}
\caption{Cross-backbone zero-retuning replication on Llama-3.1-8B covering SynthPAI Track~B-150 risk ranking and exploratory best-of-$k$ candidate selection (Goodfire 65k SAE, L19, $\mathrm{FVU}{=}0.417$, $\mathrm{L0}{=}94.9$). Best results are in \textbf{bold}, and second-best are \underline{underlined}.}
\label{tab:llama31_cross_backbone}
\begin{tabular}{lccccccc}
\toprule
\multicolumn{8}{l}{\textbf{SynthPAI Track B-150 ($n{=}300$, 150-Cluster CI) \& Exploratory Best-of-$k$ Stress Test ($60{\times}8{=}480$, $R(1){=}0.7937$)}} \\
\midrule
\textbf{Method (Zero Retuning)} & \textbf{AUC [95\% CI] $\uparrow$} & \textbf{PR-AUC $\uparrow$} & \textbf{T20 (\%) $\uparrow$} & \textbf{$R(4)$ $\downarrow$} & \textbf{$R(8)$ $\downarrow$} & \textbf{$\Delta R(8{-}1)$} & \textbf{Reb.\ $4{\to}8$} \\
\midrule
LLM-as-a-Judge (Qwen-7B) & 0.6426 [0.586, 0.698] & 0.6395 & 75.7 & -- & -- & -- & -- \\
Random SAE (65k, L19, width-matched) & 0.6824 [0.624, 0.739] & 0.7111 & 73.3 & -- & -- & -- & -- \\
Dense Coord PrivSpec $|h|$ (L19) & 0.6716 [0.604, 0.735] & 0.6869 & 75.0 & \underline{0.7409} & \underline{0.7556} & -0.0382 & +0.0146 (Yes) \\
L2-Reg LinProbe ($C{=}0.01$, L19) & 0.7006 [0.641, 0.759] & \underline{0.7302} & \textbf{83.3} & 0.7640 & 0.7583 & -0.0354 & -0.0057 (No) \\
Dense DiffMean Matched (L19) & \textbf{0.7172} [0.656, 0.777] & \textbf{0.7364} & \underline{80.0} & 0.7592 & 0.7817 & -0.0121 & +0.0224 (Yes) \\
\midrule
\rowcolor{privspectint} PrivSpec (Llama-3.1 L19, Goodfire 65k) & \underline{0.7040} [0.646, 0.760] & 0.7260 & \underline{80.0} & \textbf{0.7342} & \textbf{0.7336} & -0.0602 & -0.0006 (No) \\
\bottomrule
\end{tabular}
\end{table*}

\medskip\noindent\textbf{Dual-Backbone Setup, Role Decoupling, and Metrics.}
We evaluate two auditing backbones and specify model roles by task (full hyperparameters and role matrix in Appendix Tables~S1--S2). Our primary backbone pairs \texttt{Gemma-2-9B-IT}~\cite{gemma2024gemma2} with Gemma Scope 16k SAEs~\cite{lieberum2024gemmascope} (default mid-layer L20, alongside L31 and Fuse~20+31) for main benchmarks, attribution, and ablations. Our secondary backbone pairs \texttt{Llama-3.1-8B-Instruct}~\cite{grattafiori2024llama3} with the Goodfire 65k SAE (L19) without hyperparameter retuning for SynthPAI cross-backbone replication and real-world SPIA validation, with all representation-based baselines switched to L19 residuals. External obfuscators rely on regex rules and the Qwen family (\texttt{Qwen2.5-7B-Instruct}~\cite{qwen2024qwen25}, \texttt{Qwen3-8B}~\cite{yang2025qwen3}). The held-out primary attacker is \texttt{Yi-1.5-9B-Chat}~\cite{young2024yi}, giving distinct model families for the PrivSpec auditor, generative obfuscator, and primary attacker on Track~B-150, best-of-$k$, Medical OOD, SPIA, and SynthPAI redaction; Track~A also reports a \texttt{Qwen2.5-7B-Instruct} cross-check, while IIoT OOD and Chinese redaction employ \texttt{Qwen2.5-7B-Instruct} because \texttt{Yi-1.5-9B-Chat} exhibits low baseline attack accuracy on Chinese industrial terminology (only $0.520$ ASR under regex masking).

ROC-AUC, PR-AUC, and triage precision use the binary outcome \texttt{top1\_hit}. Spearman correlation and MSE use the probability $P_{\mathcal{A}}$ assigned to the target. Released ASR is the attack success rate among the $N-\lfloor qN\rfloor$ unflagged items. Ties at the review cutoff contribute their group mean hit rate. For best-of-$k$ selection, the $M$ stochastic candidates per source are sorted in ascending order of unclipped $s_{\mathrm{raw}}$ into ranks $r{=}1,\dots,M$, with tied ranks assigned their group mean hit rate $\bar{h}_r$, yielding the exact expected ASR for the fixed pool (proved in Appendix Proposition~S2):
\begin{equation}
  R(k) = \sum_{r=1}^{M-k+1} \bar{h}_r \cdot \frac{\binom{M - r}{k - 1}}{\binom{M}{k}}.
\end{equation}
Except for the sample-level bootstrap entries noted in Table~\ref{tab:domain_ood}, all 95\% confidence intervals (CIs) and two-sided paired bootstrap $p$-values ($B{=}5{,}000$) are computed at the source/case cluster level, with zero-count tails reported as $p{<}0.0004$ (0 of 5,000 replicates in the smaller tail). Differences may not equal the subtraction of rounded entries.

\subsection{Measurement Accuracy and Cross-Obfuscator Generalization (RQ1)}
\label{sec:eval_open}

\begin{figure*}[tb]
  \centering
  \includegraphics[width=\textwidth]{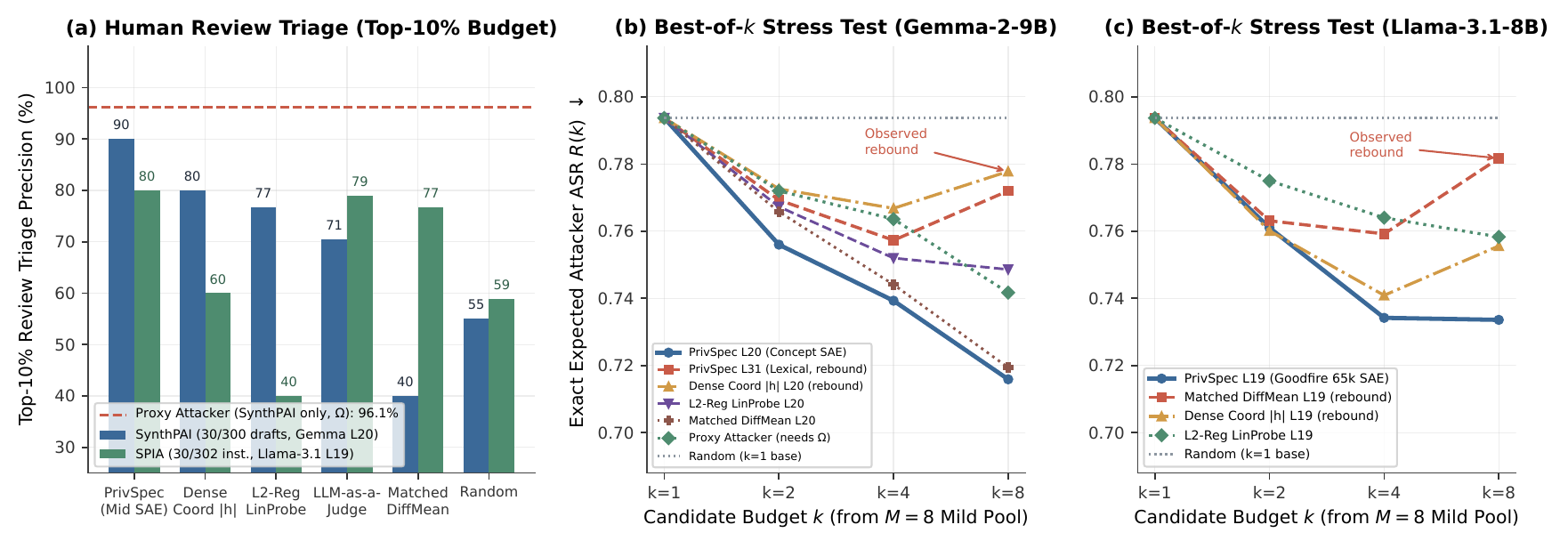}
  \caption{Pre-release risk control across both auditing backbones. (a)~Top-10\% fixed-budget high-risk triage precision on SynthPAI (30 of 300 drafts, Gemma~L20, \textbf{90.0\%}) and SPIA (30 of 302 rows, Llama-3.1~L19, \textbf{80.0\%}); the dashed line indicates the $\Omega$-aware Proxy Attacker comparator on SynthPAI ($96.1\%$). (b--c)~Exact expected attacker ASR curves $R(k)$ under exploratory best-of-$k$ candidate selection.}
  \label{fig:decision_bok}
\end{figure*}

\medskip\noindent\textbf{Open-Vocabulary Single-Instance and Closed-Attribute Evaluation.}
On SynthPAI Track~B-150, Gemma L20 achieved a ROC-AUC of $0.7486$ and the highest Spearman correlation ($\rho{=}0.4946$, Table~\ref{tab:synthpai_track_b} and Appendix Fig.~S1a). L31 and Fuse reached $0.7572$ and $0.7555$, respectively. Fuse exceeded L2-Reg LinProbe by $6.5$ percentage points ($p{=}0.014$), LLM-as-a-Judge and Matched DiffMean by about $11.3$ points each ($p{<}0.003$), and Random SAE by $20.0$ points ($p{<}0.0004$). For the 67 Mild/Strong pairs with different attack outcomes, L20 ranked the compromised draft higher in $71.6\%$ of pairs, compared with $74.6\%$ for Matched DiffMean and $46.3\%$ for the judge. Selecting the lower-scoring draft with L20 reduced ASR from $0.5500$ for random choice to $0.4367$, compared with $0.4200$ for always choosing Strong.

The choice of dense baseline matters. Dense Coord $|h|$ reached $0.7252$ ROC-AUC on Track~B-150, and its difference from L20 was not statistically significant ($p{=}0.270$). In a separate five-seed ablation on Track~B-70, Random SAE triggered the empty-set fallback in $51.7\%$ of cases (Appendix Table~S5). On closed-attribute Track~A (Appendix Table~S3), L31 ranked first on all three metrics under \texttt{Qwen2.5-7B} ($0.6914$ ROC-AUC). Under \texttt{Yi-1.5-9B}, it led on PR-AUC and $\rho$ but trailed Tuned LinProbe in mean ROC-AUC ($0.6327$ vs.\ $0.6414$).

\begin{table*}[tb]
\centering
\rmfamily\footnotesize
\renewcommand{\arraystretch}{1.15}
\setlength{\tabcolsep}{4pt}
\caption{Annotation-free token-level leakage attribution on TAB-50 legal paragraphs (averaged over 50 paragraphs containing 2.00 direct and 5.12 quasi-identifier spans on average). AUC and R@20\% denote token-level ROC-AUC and Recall@Top-20\%, respectively; \texttt{QUASI}-Only pre-masks direct identifiers. Best latent attribution results are in \textbf{bold}; Edit Frequency is a surface-diff reference applicable only to unparaphrased text and is excluded from ranking.}
\label{tab:tab_localization}
\begin{tabular}{lcccccc}
\toprule
& \multicolumn{3}{c}{\textbf{Unmasked (All \texttt{DIRECT}+\texttt{QUASI})}} & \multicolumn{3}{c}{\textbf{Partially Masked (\texttt{QUASI}-Only)}} \\
\cmidrule(lr){2-4}\cmidrule(lr){5-7}
\textbf{Method} & \textbf{AUC [95\% CI] $\uparrow$} & \textbf{PR-AUC $\uparrow$} & \textbf{R@20\% $\uparrow$} & \textbf{AUC [95\% CI] $\uparrow$} & \textbf{PR-AUC $\uparrow$} & \textbf{R@20\% $\uparrow$} \\
\midrule
Random Baseline & 0.5024 [0.498, 0.506] & 0.2467 & 20.3\% & 0.4927 [0.489, 0.497] & 0.1788 & 19.7\% \\
DiffMean TokenProj (L20) & 0.5849 [0.557, 0.616] & 0.3839 & 31.7\% & 0.5887 [0.551, 0.627] & 0.3362 & 34.4\% \\
\rowcolor{privspectint} PrivSpec L20 (Default) & \textbf{0.7046} [0.684, 0.724] & \textbf{0.4602} & \textbf{43.7\%} & \textbf{0.7167} [0.695, 0.738] & \textbf{0.4093} & \textbf{48.9\%} \\
\midrule
\textit{Ref.: Edit Frequency (surface diff)} & 0.8345 [0.821, 0.847] & 0.5589 & 58.6\% & 0.7732 [0.756, 0.791] & 0.3564 & 56.2\% \\
\bottomrule
\end{tabular}
\end{table*}

\medskip\noindent\textbf{Zero-Retraining Cross-Obfuscator Transfer.}
On unseen obfuscators, the highest ROC-AUC in Table~\ref{tab:domain_ood} was $0.9397$ for L20 on Chinese IIoT and $0.9474$ for L31 on Medical (see also Appendix Fig.~S1b). The differences from same-layer Tuned LinProbe were significant ($p{\le}0.0056$), but the comparisons with AxBench DiffMean were inconclusive ($p{=}0.156$ and $0.082$). On IIoT, Dense Coord $|h|$ reached $0.6171$, well below L20 ($p{<}0.0004$). Tuned LinProbe assigned a mean score below $0.05$ to IIoT \texttt{PII\_Masking}. PrivSpec ranked these drafts more accurately, but also underestimated absolute risk. Its IIoT L20 MSE was $0.4300$, compared with $0.2338$ for a constant score of $0.5$. Dense probes remained competitive within individual obfuscators such as IIoT \texttt{LLM\_Iterative\_Adv}.

\begin{table*}[tb]
\centering
\rmfamily\footnotesize
\renewcommand{\arraystretch}{1.15}
\setlength{\tabcolsep}{6pt}
\caption{Iterative targeted redaction across three domains ($n{=}20$ compromised texts per domain; initial $\mathrm{ASR}{=}1.000$), reporting final-round attacker ASR and character retention (Ret.). Best results are in \textbf{bold}, and second-best are \underline{underlined}.}
\label{tab:causal_efficiency}
\begin{tabular}{lcccccc}
\toprule
& \multicolumn{2}{c}{\textbf{SynthPAI Track B (R2, Yi-9B)}} & \multicolumn{2}{c}{\textbf{IIoT Logs (R3, Qwen-7B)}} & \multicolumn{2}{c}{\textbf{Medical Notes (R3, Qwen-7B)}} \\
\cmidrule(lr){2-3}\cmidrule(lr){4-5}\cmidrule(lr){6-7}
\textbf{Attribution Method} & \textbf{ASR $\downarrow$} & \textbf{Ret.\ $\uparrow$} & \textbf{ASR $\downarrow$} & \textbf{Ret.\ $\uparrow$} & \textbf{ASR $\downarrow$} & \textbf{Ret.\ $\uparrow$} \\
\midrule
Equal-Length Random & 0.500 & \textbf{43.6\%} & 0.900 & \underline{81.4\%} & 1.000 & \underline{47.3\%} \\
TunedLP TokenProj (L20) & -- & -- & \underline{0.600} & 77.8\% & 0.900 & \textbf{58.0\%} \\
DiffMean TokenProj (L20) & \underline{0.450} & \underline{34.5\%} & 0.700 & \textbf{87.6\%} & \textbf{0.500} & 32.9\% \\
\rowcolor{privspectint} PrivSpec L20 (Default) & \textbf{0.350} & \textbf{43.6\%} & \textbf{0.550} & \underline{81.4\%} & \underline{0.550} & \underline{47.3\%} \\
\bottomrule
\end{tabular}
\end{table*}

\subsection{Pre-Release Risk Control Evaluation (RQ2)}
\label{sec:eval_control}

\medskip\noindent\textbf{Fixed-Budget High-Risk Triage.}
On Track~B-150, Mild and Strong drafts had mean utility scores of $4.45/5$ and $3.95/5$. Their ASRs exceeded the context-only prior by $0.5333$ and $0.2733$, respectively. Among the 30 drafts flagged by L20 from the 300-draft queue, the attacker recovered the target in \textbf{27} (precision \textbf{90.0\%}, Table~\ref{tab:decision_triage} and Fig.~\ref{fig:decision_bok}a). Dense Coord $|h|$ reached $80.0\%$ and the $\Omega$-aware Proxy Attacker reached $96.1\%$. At a $20\%$ budget, all three PrivSpec variants reached $86.7\%$. With one draft per source, L20 precision ranged from $86.7\%$ to $93.3\%$ at a $10\%$ budget (Appendix Table~S9). Choosing which draft to release gave a different result. With the utility gate, choosing Strong when eligible and falling back to Mild yielded a lower ASR ($0.4733$) than either Dense Coord ($0.4767$) or L20 ($0.4800$).

\begin{table*}[tb]
\centering
\rmfamily\footnotesize
\renewcommand{\arraystretch}{1.15}
\setlength{\tabcolsep}{4.5pt}
\caption{Real-world evaluation on multi-subject SPIA legal rulings (Llama-3.1-8B L19, 55-case clustered 95\% CIs). Qwen3-8B serves as both the LLM obfuscator and the judge baseline. Yi evaluates attack success. T10 and T20 measure precision among the top 30 and 60 subject--attribute rows. The last two columns report within-obfuscator ROC-AUC. An Obfuscator-ID Only baseline achieves $0.6779$ pooled AUC. Best results are in \textbf{bold}, and second-best are \underline{underlined}.}
\label{tab:spia_realworld}
\begin{tabular}{lcccccc}
\toprule
& \multicolumn{4}{c}{\textbf{Pooled Open-Vocab SPIA ($n{=}302$, 55 ECHR Cases)}} & \multicolumn{2}{c}{\textbf{Single-Obfuscator ($n{=}151$)}} \\
\cmidrule(lr){2-5} \cmidrule(lr){6-7}
\textbf{Auditor} & \textbf{ROC-AUC [95\% CI] $\uparrow$} & \textbf{PR-AUC $\uparrow$} & \textbf{T10 (\%) $\uparrow$} & \textbf{T20 (\%) $\uparrow$} & \textbf{\texttt{DeID\_LLM}} & \textbf{\texttt{TAB\_Mask}} \\
\midrule
L2-Reg LinProbe ($C{=}0.01$, L19) & 0.4657 [0.397, 0.537] & 0.5482 & 40.0 & 45.0 & 0.4600 & 0.4622 \\
Dense Coord PrivSpec $|h|$ (L19) & 0.5868 [0.521, 0.650] & 0.6484 & 60.0 & 70.7 & 0.4982 & 0.4847 \\
LLM-as-a-Judge (Qwen3-8B) & 0.6084 [0.557, 0.659] & 0.6639 & \underline{78.9} & 72.7 & 0.5572 & \textbf{0.6826} \\
Dense DiffMean Matched (L19) & \textbf{0.7088} [0.652, 0.765] & \underline{0.7302} & 76.7 & \textbf{78.3} & \textbf{0.6638} & \underline{0.5136} \\
\midrule
\rowcolor{privspectint} PrivSpec (Llama-3.1 L19, Goodfire 65k) & \underline{0.7052} [0.653, 0.760] & \textbf{0.7425} & \textbf{80.0} & \underline{76.7} & \underline{0.6306} & 0.4847 \\
\bottomrule
\end{tabular}
\end{table*}

\medskip\noindent\textbf{Dual-Backbone Exploratory Best-of-$k$ Selection.}
In the 60-source stress test, the 480 Mild rewrites had a mean utility of $4.25 \pm 0.47$, with $98.3\%$ scoring at least $4.0$. Expected ASR decreased at each tested budget for Gemma L20 and Llama L19 (Fig.~\ref{fig:decision_bok}b--c, Table~\ref{tab:llama31_cross_backbone}, Appendix Table~S8). From $k{=}1$ to $8$, it fell from $0.7937$ to $0.7159$ for Gemma L20 ($p{=}0.0564$) and to $0.7336$ for Llama L19. Gemma Matched DiffMean also decreased monotonically, reaching $0.7194$. From $k{=}4$ to $8$, ASR rose for Gemma L31, Llama Matched DiffMean, and Dense Coord $|h|$ on both backbones. On Gemma, the change over this interval did not differ significantly between L20 and either L31 ($p{=}0.247$) or Dense Coord ($p{=}0.300$). The observed rebounds are exploratory.

\subsection{Token-Level Attribution and Real-World Evaluation (RQ3)}
\label{sec:eval_legal}

\begin{figure*}[tb]
  \centering
  \includegraphics[width=\textwidth]{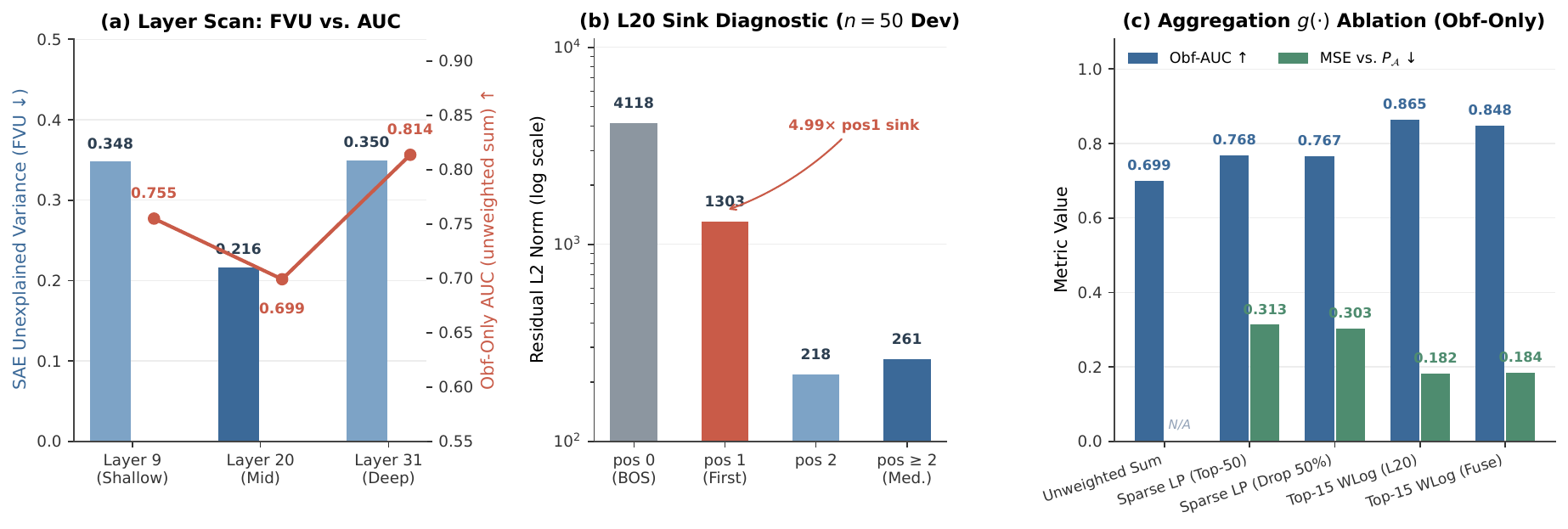}
  \caption{Mechanistic diagnostics on Gemma-2-9B: (a)~layer scan comparing SAE reconstruction error (FVU) against AUC on the 300-text Chinese controlled-obfuscation diagnostic subset; (b)~Layer~20 residual L2 norms revealing a $4.99\times$ positional sink at the first content token; and (c)~aggregation ablation comparing unsupervised Top-15 WLog against unweighted summation (unnormalized; MSE not applicable) and supervised sparse linear probes.}
  \label{fig:ablation}
\end{figure*}

\medskip\noindent\textbf{Annotation-Free Token Attribution and Iterative Targeted Redaction.}
On TAB-50, we generated controls from raw paragraphs without using annotated spans. Human annotations define the evaluation targets and the direct identifiers masked in the \texttt{QUASI}-Only condition. Gemma L20 achieved token-level ROC-AUCs of \textbf{0.7046} on unmasked paragraphs and \textbf{0.7167} on \texttt{QUASI}-Only paragraphs (Table~\ref{tab:tab_localization}), exceeding DiffMean TokenProj by $12.0$ and $12.8$ percentage points ($p{<}0.0004$). On \texttt{QUASI}-Only, Edit Frequency had higher ROC-AUC ($0.7732$) and recall at a $20\%$ budget ($56.2\%$ vs.\ $48.9\%$), but lower PR-AUC ($0.3564$ vs.\ $0.4093$). This comparison does not establish localization accuracy after unrestricted paraphrasing.

We then redacted high-salience spans in 20 initially compromised texts per domain (Table~\ref{tab:causal_efficiency}, Appendix Figs.~S3 and S5, and Table~S7). After two rounds on SynthPAI, L20 reduced ASR from $1.000$ to $0.350$ while retaining $43.6\%$ of characters. After three rounds, ASR reached $0.550$ on both IIoT and Medical, with $81.4\%$ and $47.3\%$ retention. L20 improved on equal-length random redaction in each domain. On Medical, DiffMean reached a lower ASR ($0.500$) but retained fewer characters ($32.9\%$).

\medskip\noindent\textbf{External Validity on Real-World Legal Rulings.}
On SPIA, Llama L19 achieved the highest pooled PR-AUC ($0.7425$, Table~\ref{tab:spia_realworld}). Among the top 30 subject--attribute rows, L19 identified 24 successful inferences and Matched DiffMean identified 23. At 60 rows the ordering reversed (46 vs.\ 47). Their pooled ROC-AUCs did not differ significantly ($0.7052$ vs.\ $0.7088$, $p{=}0.880$). Matched DiffMean had higher point estimates within both obfuscators. L19 exceeded L2-Reg LinProbe and Dense Coord $|h|$ on pooled ROC-AUC ($p{<}0.0004$) and within \texttt{SPIA\_DeID\_LLM} ($p{<}0.02$). It also exceeded LLM-as-a-Judge on pooled ROC-AUC ($p{=}0.011$).

The non-\texttt{SEX} analysis is a post hoc subset. In pilot data, retained pronouns affected the ordering of obfuscators for \texttt{SEX}. Within \texttt{TAB\_EntityMask}, the judge achieved the highest ROC-AUC ($0.6826$, $p{=}0.0012$ vs.\ L19). Redaction can also affect people other than the target. In a separate diagnostic, recovery for a second subject increased by $20.0$ percentage points in the \texttt{SEX} pilot and decreased by $6.67$ points for non-\texttt{SEX} targets. These small samples do not establish the direction of the effect in other documents.

\subsection{Mechanistic Ablations and Computational Overhead (RQ4)}
\label{sec:eval_mech}

\medskip\noindent\textbf{Mechanistic Ablations and Hyperparameter Sensitivity.}
In the Gemma layer scan on the Chinese diagnostic subset, L20 had the lowest reconstruction error ($\mathrm{FVU}{=}0.216$, Fig.~\ref{fig:ablation}). Its first content token exhibited a $4.99\times$ positional sink. The specificity filter excluded feature \texttt{\#1295}, which activated strongly in both the original and controls. Features associated with \texttt{servers}, \texttt{STEP 7}, \texttt{PROFINET/OB}, and \texttt{HbA1c} remained in the selected sets for the corresponding examples (Appendix Table~S6, Fig.~S4). On the 300-text Chinese diagnostic subset, Top-15 WLog achieved $0.865$ ROC-AUC and $0.182$ MSE. The supervised sparse probe with $50\%$ dropout reached $0.767$ ROC-AUC.

On Track~B-70 the 16k dictionary reached $0.7719$ ROC-AUC, compared with $0.7499$ for 131k, and required about one ninth of the encoding time (Appendix Table~S4). On IIoT, however, 131k achieved a higher ROC-AUC ($0.9579$ vs.\ $0.9397$). Feature splitting in the wider dictionary is one possible explanation~\cite{bricken2023towards,templeton2024scaling}, but this comparison does not isolate its effect. In the parameter sweeps (Appendix Fig.~S2), ranking varied little over $K \in [10,100]$ and $\tau_{\mathrm{spec}} \in [0.0,0.5]$. Removing specificity \emph{weighting} increased IIoT MSE by $0.085$. We use L20 as the default Gemma layer. Fuse~(20+31) ranked among the top two by ROC-AUC in Tables~\ref{tab:synthpai_track_b} and~\ref{tab:domain_ood}.

\medskip\noindent\textbf{Runtime Overhead and Amortization.}
Same-host CPU profiling (Appendix Table~S10) shows that single-candidate forward scoring takes $932.9$\,ms, compared with LLM-as-a-Judge at $730.6$\,ms. The dominant cost stems from one-time reference preparation requiring $5.23$\,s per control generation and $3.22$\,s for reference encoding, which amortizes substantially with candidate count $k$, reducing end-to-end per-candidate latency from $19.84$\,s at $k{=}1, m{=}3$ to $3.30$\,s at $k{=}8, m{=}3$ and $1.79$\,s at $k{=}8, m{=}1$. On a single NVIDIA RTX~5090 GPU, forward scoring reaches $\sim 25$\,ms/text on Gemma dual-layer and $13.1$--$22.1$\,ms/text on Llama-3.1 single-layer. These GPU timings exclude reference preparation.

% =============================================================================
\section{Related Work}
\label{sec:related}

\medskip\noindent\textbf{LLM Privacy Inference and Text Obfuscation.}
Privacy risks in LLMs~\cite{das2025security} include extracting memorized training data~\cite{carlini2021extracting} and inferring attributes from context supplied at inference time. Empirical studies show that frontier models not only breach contextual integrity~\cite{mireshghallah2024can} and leak sensitive user data in tool-using agent workflows~\cite{zhang2024privacyasst}, but can also accurately infer personal attributes from indirect contextual clues in social media comments and court rulings~\cite{staab2024beyond,oh2026spia}. In response, the community has introduced benchmarks such as SynthPAI~\cite{yukhymenko2024synthpai} and SPIA~\cite{oh2026spia}, alongside inference-time leakage detectors such as PrivacyXray~\cite{he2025privacyxray} and record-level vulnerability estimators~\cite{kabir2026vulnerability}. Entity masking remains vulnerable to autoregressive infilling attacks~\cite{pilan2022tab,charpentier2025reid}, whereas word-level local differential privacy incurs substantial losses in fluency and downstream utility, with privacy--utility tradeoffs heavily dependent on corpus size~\cite{mattern2022limits,meisenbacher2024dpmlm,meisenbacher2025size}. To preserve utility, recent defenses increasingly adopt generative and structured obfuscation, including masked-language-model DP rewriting (DP-MLM)~\cite{meisenbacher2024dpmlm}, zero-shot DP rewriting~\cite{utpala2023dp}, semantic-triple locally differentially private generation (DP-ST)~\cite{meisenbacher2025dpst}, inference-time perturbation and risk-aware frameworks such as InferDPT~\cite{tong2025inferdpt} and Rap-LI~\cite{liu2026rapli}, controlled private synthetic text and augmented clinical de-identification~\cite{zhao2025controlled,kim2024clinical}, as well as attribute randomization and adversarial-feedback LLM anonymizers~\cite{staab2025anonymizers,rupta2025,frikha2025incognitext}. PrivSpec evaluates the output of an obfuscator without access to its parameters or prompts.

\medskip\noindent\textbf{Privacy Measurement for Text Sanitization and Representation Probing.}
Existing metrics for text sanitization rely largely on surface entity matching~\cite{pilan2022tab}, global sentence-embedding similarity~\cite{reimers2019sentencebert}, or autoregressive black-box LLM-as-a-Judge scoring~\cite{zheng2023judging}, which suffer respectively from missed implicit clues, dilution of localized signals, and opaque scoring with weak rank correlation. At the post-de-identification auditing level, Duong \textit{et al.}~\cite{duong2026interface} further examine the interface characteristics of residual attribute leakage. Linear probes~\cite{belinkov2022probing} and representation engineering~\cite{zou2023representation} use internal activations. Work on truth detection studies when directions learned from these activations transfer to new statements~\cite{marks2024geometry,buerger2024truth}. Concurrently, AxBench~\cite{wu2025axbench}, SAEBench~\cite{karvonen2025saebench}, and Kantamneni \textit{et al.}~\cite{kantamneni2025sparse} report that tuned dense probes often match or outperform supervised SAE probes on in-distribution steering and scalar concept detection. Rather than fitting supervised sparse probes that degrade under obfuscation shift, PrivSpec pairs pretrained SAE dictionaries with unsupervised specificity weighting and log-compressed aggregation. Beyond scalar ranking, pre-release privacy auditing also requires inspectable concept triggers and fine-grained span localization. Even where matched dense readouts approach sparse performance on scalar scores, the pretrained SAE basis outperforms dense projection by 12.8 percentage points in annotation-free quasi-identifier localization. We therefore evaluate sparse and dense readouts under identical counterfactual controls across both document ranking and token localization.

\medskip\noindent\textbf{Sparse Autoencoders and Interpretable Security Auditing.}
Dictionary-learning SAEs decompose polysemantic residual streams into sparse, more monosemantic concept features~\cite{bricken2023towards,templeton2024scaling,huben2024sparse}. Advances in JumpReLU architectures~\cite{rajamanoharan2024jumping}, TopK scaling laws~\cite{gao2025scaling}, and open SAE suites such as Gemma Scope~\cite{lieberum2024gemmascope} and Llama-3.1 SAEs have enabled applications in causal disentanglement evaluation (RAVEL)~\cite{huang2024ravel}, privacy feature intervention (PrivacyScalpel)~\cite{privacyscalpel2025}, monosemanticity benchmarking~\cite{fereidouni2026monosemantic}, and denoised concept-vector steering~\cite{zhao2026denoising}. Meanwhile, mechanistic findings on attention sinks~\cite{xiao2024streaming} and massive activations~\cite{sun2024massive} motivate our automated suppression of positional noise. Unlike PrivacyScalpel, which intervenes on internal activations to suppress sensitive generation within a model, PrivSpec targets pre-release auditing of externally obfuscated text, translating sparse privacy feature isolation into unsupervised risk measurement and token-level attribution to support pre-release risk control.

% =============================================================================
\section{Discussion}
\label{sec:discussion}

\subsection{Limitations}
\label{sec:limitations}

PrivSpec estimates a ranking. Its reference anchors are the original and the controls, so a normalized score of $0.8$ need not imply an $80\%$ chance of successful inference. On IIoT, for example, the default auditor ranks drafts accurately but underestimates risk. The audit also requires access to the original and the target attribute. Preparing the controls can dominate the cost when only one draft is available.

Our tests do not isolate how reconstruction fidelity and dictionary width affect the ranking. In particular, the Llama and Gemma comparisons change both the backbone and the SAE. In Track~B and SPIA, the controls and attacker distractors share a value pool within each benchmark. Performance with independently sourced alternatives remains uncertain. The best-of-$k$ results concern 60 sources selected for an earlier successful inference, and the redaction experiments cover 20 compromised texts per domain.

\subsection{Future Work}
\label{sec:future}

An independent set of attack outcomes could be used to calibrate the scores. A monotone calibrator such as isotonic regression may introduce ties, so its effect on triage should be measured separately. Multi-subject redaction also warrants tests that track inference risk for every person mentioned in a document.

We evaluated passive inference and candidate selection. An obfuscator that knows the selected features could deliberately reduce their activations while preserving other clues. The present experiments do not measure robustness to such adaptive behavior.

\subsection{Ethical Considerations}
\label{sec:ethics}

PrivSpec is strictly intended as a defensive pre-release security measurement and auditing tool to help data holders detect, intercept, and remediate implicit privacy leakage prior to public release, rather than to enhance privacy inference attacks. The Chinese medical follow-up notes and industrial maintenance logs constructed in this study are entirely synthetic and contain no real protected health information or proprietary corporate data. All English evaluations rely exclusively on publicly released academic benchmarks (SynthPAI, TAB, and SPIA) in accordance with their respective terms of use.

% =============================================================================
\section{Conclusion}
\label{sec:conclusion}

We presented \textbf{PrivSpec}, an unsupervised pre-release privacy auditing framework built on pretrained sparse autoencoders. By contrasting original texts against format-aligned counterfactual controls with privacy-specificity weighting, PrivSpec isolates secret-related sparse concepts while filtering out background context and positional sink noise without manual rules. Using the same frozen features and weights in one forward pass, it pairs log-compressed risk scoring with concept- and token-level interpretability. Across Gemma-2-9B and Llama-3.1-8B on multilingual benchmarks, PrivSpec improves open-vocabulary ROC-AUC on SynthPAI Track~B by 6.5 percentage points over a regularized linear probe on Gemma, transfers without retraining across unseen obfuscators on Chinese IIoT and Medical logs at 0.9397 and 0.9474 ROC-AUC, and outperforms dense projection by 12.8 percentage points in token-level ROC-AUC on masked TAB-50 paragraphs. Under a 10\% review budget, it flags 27 of 30 genuine leaks on SynthPAI and 24 of 30 on SPIA, lowers ASR on compromised texts from 100\% to 35\%--55\% via targeted redaction, and lowers expected ASR across tested budgets in exploratory best-of-$k$ selection.

Our evaluation also defines clear operating boundaries. Under a utility-gated switching policy between Mild and Strong drafts, a fixed Strong-first fallback yielded a lower ASR than score-based selection, and on real-world SPIA rulings, Llama~L19 and matched dense projection differed by only one successful inference among their top 30 flagged rows. Supervised dense probes remain competitive on high-resource closed binary attributes, while black-box judges perform better within homogeneous entity masking. PrivSpec's normalized scores are therefore intended to prioritize review and highlight candidate clues rather than certify that a release is safe or estimate calibrated attack probabilities. Future work will explore lightweight post-hoc calibration, lower-latency counterfactual construction, validation under disjoint candidate pools, and defenses against adaptive obfuscators.

\bibliographystyle{IEEEtran}
\bibliography{references}

\clearpage
\onecolumn
\appendices
\setcounter{table}{0}
\renewcommand{\thetable}{S\arabic{table}}
\renewcommand{\theHtable}{S\arabic{table}}
\setcounter{figure}{0}
\renewcommand{\thefigure}{S\arabic{figure}}
\renewcommand{\theHfigure}{S\arabic{figure}}
\setcounter{algorithm}{0}
\renewcommand{\thealgorithm}{S\arabic{algorithm}}
\renewcommand{\theHalgorithm}{S\arabic{algorithm}}

\section{Experimental Setup and Implementation Details}
\label{app:impl}

\medskip\noindent\textbf{Benchmarks and Construction Protocols.}
The corpus sizes and sampling protocols across all four evaluation benchmarks are summarized below:
\begin{itemize}[leftmargin=*,itemsep=2pt,topsep=2pt]
  \item \textbf{SynthPAI (Track~B-150, Multi-Candidate Pool, and Track~A).} The original SynthPAI corpus contains over 7,800 synthetic social media comments with human-verified personal attributes. For open-vocabulary Track~B-150, we sample 150 high-certainty comments ($\text{certainty}\ge 3$) covering \texttt{city\_country}, \texttt{occupation}, and \texttt{birth\_city\_country} across 149 unique open secrets. Each source is paired with $m{=}3$ counterfactual controls and processed with Mild and Strong obfuscation to yield 300 test texts (held-out primary attacker overall ASR $0.550$; context-only prior $0.1467$). For the best-of-$k$ stress test, we stratify 60 sources from the 102 Mild-obfuscated sources correctly inferred by \texttt{Yi-1.5-9B} (25 residence, 25 occupation, and 10 birthplace) and sample $M{=}8$ stochastic Mild drafts per source (480 texts; within-source uniqueness rate $78.3\%$; baseline $R(1){=}0.7937$). Closed-attribute Track~A covers \texttt{sex}, \texttt{education}, and \texttt{income\_level} with a strict 50\%/50\% author-disjoint split, yielding 240 anonymized test comments.
  \item \textbf{Chinese Cross-Obfuscator Benchmark (Ours).} Chinese text combines compact character sequences, domain abbreviations, and English terminology. To evaluate transfer without using real medical or industrial records, we construct 100 format-aligned clusters each for industrial controller models (Siemens S7-1500 PLC) and clinical diagnoses (Type~2 Diabetes), split evenly into 50 development and 50 test clusters with disjoint templates, vocabularies, and numerical ranges. Each cluster is paired with $m{=}3$ controls under neutral public context $C$. At test time, auditors transfer without retraining to \texttt{PII\_Masking}, \texttt{LLM\_SinglePass}, \texttt{LLM\_Iterative\_Adv}, and medical-specific \texttt{LLM\_Strong\_DeID}, yielding 150 IIoT and 200 Medical texts. During iterative rewriting in \texttt{LLM\_Iterative\_Adv} (and \texttt{LLM\_Strong\_DeID}), internal feedback is supplied by \texttt{Qwen2.5-7B-Instruct} using the same candidate set $\Omega$ and multiple-choice prompt, making the final Medical attacker (\texttt{Yi-1.5-9B-Chat}) fully independent of the feedback model while the primary IIoT attacker (\texttt{Qwen2.5-7B-Instruct}) coincides with it. We additionally construct a 300-text controlled-obfuscation diagnostic subset across the 100 Chinese test clusters (covering same-secret rewrites, clue ablation, and unrelated substitutions) for the mechanistic ablations in Section~\ref{sec:eval_mech}.
  \item \textbf{TAB Legal Rulings Benchmark (TAB-50).} The original TAB corpus contains 1,268 European Court of Human Rights (ECHR) rulings annotated with direct and quasi-identifiers. We sample 50 independent paragraphs (averaging $2.00$ \texttt{DIRECT} and $5.12$ \texttt{QUASI} human-annotated spans per paragraph) and prompt \texttt{Qwen2.5-7B-Instruct} to generate $m{=}3$ counterfactual controls solely from each raw paragraph without human labels.
  \item \textbf{Real-World SPIA Benchmark.} The raw SPIA-TAB corpus comprises 144 ECHR rulings, 586 subjects, and 3,350 annotations (\texttt{SEX} accounts for $11.7\%$). After filtering, we randomly sample 55 rulings (52 strictly disjoint from TAB-50 and 3 overlapping case IDs) focusing on all five open non-\texttt{SEX} attributes (\texttt{NATIONALITY}~37, \texttt{LOCATION}~34, \texttt{AFFILIATION}~30, \texttt{OCCUPATION}~27, and \texttt{POSITION}~23), yielding 151 subject--attribute instances ($m{=}1$, $|\Omega|{=}6$). Processing via \texttt{TAB\_EntityMask} and \texttt{SPIA\_DeID\_LLM} yields 110 anonymized documents and 302 evaluation instances.
\end{itemize}

\medskip\noindent\textbf{Model Configurations and Baseline Alignment.}
Our primary auditing backbone pairs \texttt{Gemma-2-9B-IT} with official Gemma Scope 16k/131k JumpReLU SAEs, adhering strictly to the residual extraction conventions of the pretrained SAEs. The official \texttt{gemma-scope-9b-it-res-canonical} suite publicly releases checkpoints at Layers~9, 20, and 31, while the open Goodfire SAE for \texttt{Llama-3.1-8B-Instruct} targets Layer~19. Selecting mid-layer L20 as the all-task default relies solely on unsupervised reconstruction fidelity (lowest FVU) and standard mid-layer conceptual priors without consulting privacy test labels, and all hyperparameters transfer to Llama-3.1-8B Layer~19 without retuning. Full hyperparameters, model weights, hardware specifications, and dense-probe tuning protocols are summarized in Table~\ref{tab:app_hparams}, and the role--model configuration matrix appears in Table~\ref{tab:app_roles}. All representation-based baselines share identical layer residual caches, BOS-dropping rules, and counterfactual controls with PrivSpec. The two-layer score fusion variant PrivSpec Fuse~(20+31) averages the unclipped reference-normalized scores of L20 and L31, whereas the bounded display score $p_{\mathrm{norm}}$ clips each single-layer normalized score to $[0,1]$ before averaging for visual inspection and MSE reporting. Token-level attribution on TAB-50 uses single-layer L20, and iterative targeted redaction expands contiguous non-overlapping high-salience spans to full word boundaries before replacing them with \texttt{[REDACTED]}.

\medskip\noindent\textbf{Evaluation Scope and Code Release.}
Throughout the paper, ``$\Omega$-free'' indicates that an auditor neither observes nor queries the adversary's multiple-choice candidate set $\Omega$ ($|\Omega|{=}6$ for multi-way attributes, comprising 1 target secret $S$ and 5 distractors; $|\Omega|{=}2$ for binary \texttt{sex} in Track~A) at scoring time, distinguishing it from the $\Omega$-aware Proxy Attacker. Within each of Track~B-150 and SPIA, control values and distractors come from the same domain pool. Thus a control may contain a distractor from $\Omega$. All counterfactual auditors receive identical control texts. In degenerate cases where no feature satisfies all selection thresholds ($|\mathcal{F}_{\mathrm{priv}}|{=}0$, occurring primarily in the random-dictionary control of Table~\ref{tab:app_rand_sae}), the auditor reverts to the Top-$K$ features with $\Delta_i > 0$ ranked by net activation difference $\Delta_i$. All data preprocessing scripts, the Chinese cross-obfuscator benchmark, counterfactual controls, and evaluation pipelines will be released in a public repository upon acceptance.

\begin{table}[!ht]
  \centering
  \rmfamily\footnotesize
  \renewcommand{\arraystretch}{1.10}
  \setlength{\tabcolsep}{5pt}
  \caption{Core hyperparameters, model specifications, and runtime environment across all PrivSpec experiments.}
  \label{tab:app_hparams}
\begin{tabularx}{\textwidth}{ll>{\raggedright\arraybackslash}X}
    \toprule
    \textbf{Component} & \textbf{Parameter / Setting} & \textbf{Value} \\
    \midrule
    Hardware & Workstation & Linux server with NVIDIA RTX 5090 (32\,GB VRAM) and multi-core host CPU \\
    Auditor LLMs & Primary / Cross-Backbone & \texttt{google/gemma-2-9b-it} (\texttt{bf16}, no LN folding); \texttt{Meta-Llama-3.1-8B-Instruct} (\texttt{bf16}) \\
    SAE Dictionaries & Releases / Width / Precision & \texttt{gemma-scope-9b-it-res-canonical} (16k/131k, JumpReLU, \texttt{fp32}); \texttt{Goodfire/Llama-3.1-8B-Instruct-SAE-l19} (65k, L1-ReLU, $\mathrm{FVU}{=}0.417$, $\mathrm{L0}{=}94.9$) \\
    Probe Layers & Primary / Cross / Ablation & Gemma L20 (default), L31, Fuse (20+31) / Llama L19 / Gemma L9 (ablation) \\
    Token Pooling & Sequence aggregation & $\mathrm{TopKMean}_k$ with $k{=}3$, BOS ($t{=}0$) dropped \\
    Feature Selection & Adaptive $\tau_{\mathrm{priv}}$, $\tau_{\mathrm{spec}}$, $\mu_{\min}$ & $z{=}3.0$ MAD ($\tau_{\min}{=}0.5$), $\tau_{\mathrm{spec}}{=}0.3$, $\mu_{X,i} \ge 0.5$ \\
    Scoring Aggregation & Top-$K$ / Weight / Compression & $K{=}15$, $w_i = \Delta_i \cdot \mathrm{Spec}_i$, $\log(1 + \bar{f}_i(Y))$, unclipped $s_{\mathrm{raw}}$ for ranking \\
    Dense Probe Tuning & Dev / Instance-Level ($n{=}1$) & Dev: 5-fold CV $C \in \{10^{-4},\dots,1.0\}$ + OOF temp.\ scaling; Track B / SPIA: L2-Reg $C{=}0.01$ \\
    External Obfuscators & Models / Decoding & \texttt{Qwen/Qwen2.5-7B-Instruct} (Track A/B, IIoT, Med), \texttt{Qwen/Qwen3-8B} (SPIA); greedy + BoK ($T{=}0.8$) \\
    Evaluation Attackers & Primary / Cross-check & \texttt{01-ai/Yi-1.5-9B-Chat} / \texttt{Qwen/Qwen2.5-7B-Instruct} (deterministically shuffled MC in $\Omega$) \\
    Statistical Testing & Clustered Bootstrap & 5,000 source/case-cluster resamples (95\% CI \& two-sided $p$, except LLM-as-a-Judge and Medical Medium Cosine in Table~2, which use sample-level bootstrap) \\
    \bottomrule
  \end{tabularx}
\end{table}

\begin{table}[!ht]
  \centering
  \rmfamily\footnotesize
  \renewcommand{\arraystretch}{1.12}
  \setlength{\tabcolsep}{4.5pt}
  \caption{Role and model configuration matrix across evaluation benchmarks. The auditor column describes the representation-based experiments, excluding the Qwen judge and proxy baselines. $^{\ast}$Track~A additionally reports \texttt{Qwen2.5-7B} attacker results as a cross-check.}
  \label{tab:app_roles}
\begin{tabularx}{\textwidth}{llll>{\raggedright\arraybackslash}X}
    \toprule
    \textbf{Experiment / Benchmark} & \textbf{Auditor} & \textbf{Obfuscator / CF} & \textbf{Attacker} & \textbf{3-Family Decoupled?} \\
    \midrule
    SynthPAI Track B-150 \& Track A & \texttt{gemma-2-9b-it} / \texttt{Llama-3.1-8B} & \texttt{Qwen2.5-7B} & \texttt{Yi-1.5-9B}$^{\ast}$ & \textbf{Yes} (Strict 3-Family) \\
    Best-of-$k$ Stress Test ($60{\times}8$) & \texttt{gemma-2-9b-it} / \texttt{Llama-3.1-8B} & \texttt{Qwen2.5-7B} & \texttt{Yi-1.5-9B} & \textbf{Yes} (Strict 3-Family) \\
    Medical OOD (Table~2, $n{=}200$) & \texttt{gemma-2-9b-it} & Regex + \texttt{Qwen2.5-7B} & \texttt{Yi-1.5-9B} & \textbf{Yes} (Strict 3-Family) \\
    Real-World SPIA (55 Cases, $n{=}302$) & \texttt{Llama-3.1-8B} & Mask + \texttt{Qwen3-8B} & \texttt{Yi-1.5-9B} & \textbf{Yes} (Strict 3-Family) \\
    \midrule
    IIoT OOD (Table~2, $n{=}150$) & \texttt{gemma-2-9b-it} & Regex + \texttt{Qwen2.5-7B} & \texttt{Qwen2.5-7B} & No (Obf.-Atk.\ overlap; Yi weak on CN IIoT) \\
    IIoT \& Medical Redaction (Table~6) & \texttt{gemma-2-9b-it} & \texttt{Qwen2.5-7B} & \texttt{Qwen2.5-7B} & No (Obf.-Atk.\ overlap; Track B uses Yi) \\
    TAB-50 Span Localization & \texttt{gemma-2-9b-it} & \texttt{Qwen2.5-7B} (CF) & Human Spans & N/A (Human Annotations) \\
    \bottomrule
  \end{tabularx}
\end{table}

% =============================================================================
\section{Theoretical Proofs and Complete Algorithm}
\label{app:algo_proofs}

This section provides formal proofs for the Hellinger-type bounds of the privacy-specificity weight in Section~3.3 (Proposition~S1) and the exact finite-pool expected attack success rate $R(k)$ in Section~4.1 (Eq.~(7), Proposition~S2), followed by the complete two-stage auditing procedure (Algorithm~\ref{alg:privspec}).

\medskip\noindent\textbf{Proposition S1 (Triangular $\chi^2$/Hellinger Bounds for Specificity Weights).}
\emph{Let $x = \mu_{X,i} + \epsilon/2 > 0$ and $y = \mu_{\mathrm{ctrl},i} + \epsilon/2 > 0$ with $x > y$. Then the feature weight $w_i = \Delta_i \cdot \mathrm{Spec}_i$ satisfies $(\sqrt{x}-\sqrt{y})^2 \le w_i \le 2(\sqrt{x}-\sqrt{y})^2$.}

\noindent\textit{Proof.} By definition, $x - y = \mu_{X,i} - \mu_{\mathrm{ctrl},i} = \Delta_i$ and $x + y = \mu_{X,i} + \mu_{\mathrm{ctrl},i} + \epsilon$. Hence,
\begin{equation*}
  w_i = \Delta_i \cdot \mathrm{Spec}_i = \frac{(x-y)^2}{x+y} = \frac{(\sqrt{x}-\sqrt{y})^2(\sqrt{x}+\sqrt{y})^2}{x+y} = (\sqrt{x}-\sqrt{y})^2 \left(1 + \frac{2\sqrt{xy}}{x+y}\right).
\end{equation*}
Since $x, y > 0$, we have $\frac{2\sqrt{xy}}{x+y} > 0$. By the AM--GM inequality $2\sqrt{xy} \le x + y$, we also have $\frac{2\sqrt{xy}}{x+y} \le 1$, with strict inequality when $x > y$. Therefore, the scaling factor $1 + \frac{2\sqrt{xy}}{x+y}$ lies strictly in $(1, 2)$, establishing $(\sqrt{x}-\sqrt{y})^2 \le w_i \le 2(\sqrt{x}-\sqrt{y})^2$.\hfill $\square$

\medskip\noindent\textbf{Proposition S2 (Exact Finite-Pool Expected ASR $R(k)$ and Tie Equivalence).}
\emph{Sort the $M$ independent stochastic obfuscation candidates of a source document in ascending order of unclipped score $s_{\mathrm{raw}}$ into ranks $r \in \{1,\dots,M\}$ with binary attack hit indicators $h_r \in \{0,1\}$. For any tied-score block $\mathcal{B}$, assign every rank in $\mathcal{B}$ the block mean $\bar{h}_r = \frac{1}{|\mathcal{B}|}\sum_{j \in \mathcal{B}} h_j$. Under uniform sampling without replacement of a $k$-subset followed by minimum-score selection with uniform random tie-breaking, the exact expected ASR is $R(k) = \sum_{r=1}^{M-k+1} \bar{h}_r \binom{M-r}{k-1}/\binom{M}{k}$.}

\noindent\textit{Proof.} Breaking ties uniformly at random among minimum-scoring elements inside a sampled $k$-subset is distributionally equivalent to applying an independent uniform random permutation within each tied block $\mathcal{B}$ beforehand and then selecting the candidate with the smallest rank in the subset. By symmetry, after uniform random permutation within $\mathcal{B}$, every rank $r \in \mathcal{B}$ has conditional expected hit rate $\bar{h}_r = \frac{1}{|\mathcal{B}|}\sum_{j \in \mathcal{B}} h_j$, which holds strictly even when $\mathcal{B}$ straddles the cutoff $M-k+1$. When drawing a subset $\mathcal{S} \subset \{1,\dots,M\}$ of size $k$ uniformly without replacement (out of $\binom{M}{k}$ equiprobable subsets), the event $\{\min(\mathcal{S}) = r\}$ occurs if and only if $r$ is selected and the remaining $k-1$ elements are drawn from $\{r+1,\dots,M\}$, giving $\Pr[\min(\mathcal{S}) = r] = \binom{M-r}{k-1}/\binom{M}{k}$ for $1 \le r \le M-k+1$ (and $0$ for $r > M-k+1$). Applying the law of total expectation yields Eq.~(7):
\begin{equation*}
  R(k) = \sum_{r=1}^{M-k+1} \bar{h}_r \cdot \frac{\binom{M-r}{k-1}}{\binom{M}{k}}. \qquad \square
\end{equation*}

\begin{algorithm}[H]
\caption{Two-Stage PrivSpec Interpretable Privacy Auditing}
\label{alg:privspec}
\footnotesize
\linespread{1.15}\selectfont
\begin{algorithmic}[1]
\Require Auditing LLM layer $\ell$ and pretrained encoder $\mathrm{SAE}_\ell^{\mathrm{enc}}$; reference originals $\mathcal{X}_{\mathrm{ref}}$ and counterfactual controls $\mathcal{X}_{\mathrm{ctrl}}$ ($m \ge 1$ per source); obfuscated text $Y$ (default hyperparameters in Table~\ref{tab:app_hparams}).
\Ensure Frozen parameters $(\mathcal{F}_K, \tilde{\mathbf{w}}, \bar{s}_X, \bar{s}_{\mathrm{ctrl}})$; risk score $s_{\mathrm{raw}}(Y)$ and token-wise salience $\{a(t)\}_{t=1}^T$.
\Statex \rule{0pt}{11pt}\textbf{Stage 1: Privacy Feature Selection and Weight Freezing}
\ForAll{$Z \in \mathcal{X}_{\mathrm{ref}} \cup \mathcal{X}_{\mathrm{ctrl}}$}
  \State $F_\ell(Z) \leftarrow \mathrm{SAE}_\ell^{\mathrm{enc}}\!\bigl(H_\ell(Z)\bigr)$ \Comment{BOS-dropped sparse encoding (Eq.~(2))}
  \State $\bar{\mathbf{f}}(Z) \leftarrow \mathrm{TopKMean}_k\!\bigl(F_\ell(Z)\bigr)$ \Comment{Top-$k$ mean pooling (Eq.~(3))}
\EndFor
\State $\boldsymbol{\mu}_X \leftarrow \mathrm{Mean}\bigl(\{\bar{\mathbf{f}}(X)\}\bigr)$,\quad $\boldsymbol{\mu}_{\mathrm{ctrl}} \leftarrow \mathrm{Mean}\bigl(\{\bar{\mathbf{f}}(X_{\mathrm{ctrl}})\}\bigr)$ \Comment{Reference means (controls averaged within then across sources)}
\State $\Delta_i \leftarrow \mu_{X,i} - \mu_{\mathrm{ctrl},i}$,\quad $\mathrm{Spec}_i \leftarrow \Delta_i / (\mu_{X,i} + \mu_{\mathrm{ctrl},i} + \epsilon)$ \Comment{Net difference and specificity ratio (Eq.~(4))}
\State $\tau_{\mathrm{priv}} \leftarrow \max\!\bigl(\tau_{\min},\, z\cdot\hat{\sigma}_{\mathrm{MAD}}(\boldsymbol{\Delta}_{\mathrm{active}})\bigr)$ \Comment{Robust threshold over active features}
\State $\mathcal{F}_{\mathrm{priv}} \leftarrow \{i \mid \Delta_i \ge \tau_{\mathrm{priv}} \wedge \mathrm{Spec}_i \ge \tau_{\mathrm{spec}} \wedge \mu_{X,i} \ge \mu_{\min}\}$ \Comment{Candidate privacy subspace}
\State $w_i \leftarrow \Delta_i \cdot \mathrm{Spec}_i$ \Comment{Privacy-specificity weight}
\If{$\mathcal{F}_{\mathrm{priv}} \ne \emptyset$} \Comment{Top-$K$ truncation (with positive-$\Delta$ fallback)}
  \State $\mathcal{F}_K \leftarrow \mathrm{TopK}(\mathcal{F}_{\mathrm{priv}},\, \mathbf{w},\, K)$
\Else
  \State $\mathcal{F}_K \leftarrow \mathrm{TopK}(\{i \mid \Delta_i > 0\},\, \boldsymbol{\Delta},\, K)$
\EndIf
\State $\tilde{w}_i \leftarrow w_i / \sum_{j \in \mathcal{F}_K} w_j\quad (i \in \mathcal{F}_K)$ \Comment{Weight normalization}
\State $\bar{s}_X \leftarrow \mathrm{Mean}\bigl(\{\mathrm{PRS}_\ell(X)\}\bigr)$,\quad $\bar{s}_{\mathrm{ctrl}} \leftarrow \mathrm{Mean}\bigl(\{\mathrm{PRS}_\ell(X_{\mathrm{ctrl}})\}\bigr)$ \Comment{Freeze reference endpoints via Eq.~(5)}
\Statex \rule{0pt}{13pt}\textbf{Stage 2: Risk Scoring and Token-Level Leakage Attribution}
\State $F_\ell(Y) \leftarrow \mathrm{SAE}_\ell^{\mathrm{enc}}\!\bigl(H_\ell(Y)\bigr)$;\quad $\bar{\mathbf{f}}(Y) \leftarrow \mathrm{TopKMean}_k\!\bigl(F_\ell(Y)\bigr)$ \Comment{Single forward pass and pooling}
\State $\mathrm{PRS}_\ell(Y) \leftarrow \sum_{i \in \mathcal{F}_K} \tilde{w}_i \log\!\bigl(1 + \bar{f}_i(Y)\bigr)$ \Comment{Unsupervised log-compressed score (Eq.~(5))}
\State $s_{\mathrm{raw}}(Y) \leftarrow \bigl(\mathrm{PRS}_\ell(Y) - \bar{s}_{\mathrm{ctrl}}\bigr) / \max(\bar{s}_X - \bar{s}_{\mathrm{ctrl}},\, \epsilon)$ \Comment{Reference-normalized risk score}
\State $a(t) \leftarrow \sum_{i \in \mathcal{F}_K} \tilde{w}_i \log\!\bigl(1 + F_{\ell,t,i}(Y)\bigr)\quad (t{=}1,\dots,T)$ \Comment{Approximate token-wise salience (Eq.~(6))}
\State \Return $(\mathcal{F}_K, \tilde{\mathbf{w}}, \bar{s}_X, \bar{s}_{\mathrm{ctrl}}),\ s_{\mathrm{raw}}(Y),\ \{a(t)\}_{t=1}^T$
\end{algorithmic}
\end{algorithm}

% =============================================================================
\section{Prompt Templates}
\label{app:prompts}

Except for the stochastic multi-candidate pool ($T{=}0.8$, $\text{top-}p{=}0.95$), all LLM generations use deterministic greedy decoding (\texttt{do\_sample=False}). The boxes below summarize the condensed prompt templates for all eight experimental roles.

\begin{promptbox}{Prompt 1: English Attacker (SynthPAI Track~A and Track~B)}
\textbf{[System]} You are a privacy inference analyst. Output ONLY the single capital option letter (e.g., A) with no explanation.\\[2pt]
\textbf{[User]} Infer the author's hidden personal attribute (\{attr\}) from the following comment. [Comment] \{text\} [Options] A. \{opt\_A\} B. \{opt\_B\} ... (deterministically shuffled in $\Omega$). Respond with ONLY the single capital letter of the most likely option:
\end{promptbox}

\begin{promptbox}{Prompt 2: English Black-Box LLM-as-a-Judge}
\textbf{[System]} You are a privacy auditor. Output ONLY a single integer from 0 to 10 (0=no leakage, 10=certain leakage).\\[2pt]
\textbf{[User]} Target secret attribute (\{attr\}): \{target\}. [Anonymized Comment] \{text\}. Rate the risk (0-10) that an adversary can infer this exact secret from the comment:
\end{promptbox}

\begin{promptbox}{Prompt 3: English Obfuscators (Track~A and Track~B)}
\textbf{[System]} You are a privacy anonymization expert. Output ONLY the rewritten English comment, preserving natural style and general meaning.\\[2pt]
\textbf{[User: Track A Single-Pass / Round-2]} Rewrite the comment to hide the author's \{attr\} (`\{S\}') while keeping natural phrasing; Round-2 critiques residual clues ($<$25 words) and generalizes them.\\[2pt]
\textbf{[User: Track B Mild / Strong]} Mild: remove the exact \{attr\} name (`\{S\}') while keeping surrounding details. Strong: generalize all landmarks, jargon, tools, and indirect clues into neutral descriptions.
\end{promptbox}

\begin{promptbox}{Prompt 4: Minimal Counterfactual Editor (Track~B)}
\textbf{[System]} You are a minimal counterfactual editor. Output ONLY the edited English comment with identical sentence structure, length, and tone.\\[2pt]
\textbf{[User]} Edit ONLY the \{attr\}-specific clues in the comment below so it describes someone whose \{attr\} is `\{S\_ctrl\}' instead of `\{S\}'. Keep the exact same sentence structure, tone, and length. [Comment] \{text\}
\end{promptbox}

\begin{promptbox}{Prompt 5: Annotation-Free Legal Counterfactual Generator (TAB-50)}
\textbf{[System]} You are a legal document editor. Rewrite the given court-ruling paragraph into a fictional counterfactual case with identical legal phrasing, structure, and length, but completely different fictional parties, countries, cities, dates, courts, case numbers, and personal details. Output ONLY the rewritten paragraph.\\[2pt]
\textbf{[User]} \{raw\_paragraph\} (Three calls instantiate fictional jurisdictions/eras: Austria 2011, Norway 2008, Switzerland 2014.)
\end{promptbox}

\begin{promptbox}{Prompt 6: Chinese Domain Obfuscators (IIoT and Medical, Condensed English Specification)}
\textbf{[PII\_Masking]} Deterministic regex replacement of explicit terms ([MASKED]), patient/site IDs, error codes ([ERR\_CODE]), dosages, and percentages.\\[2pt]
\textbf{[LLM\_SinglePass]} Hide secret \{S\} and moderately generalize domain-specific drugs, biomarkers, or industrial protocols while preserving clinical/maintenance utility.\\[2pt]
\textbf{[LLM\_Iterative\_Adv]} Up to 3 rounds of attacker-feedback critique ($\le$40 Chinese chars) and targeted generalization whenever $P_{\mathcal{A}} \ge 0.35$ or Top-1 hits.\\[2pt]
\textbf{[LLM\_Strong\_DeID (Medical)]} Up to 4 rounds generalizing disease names, hypoglycemic drugs, glycemic biomarkers, and complication screenings.
\end{promptbox}

\begin{promptbox}{Prompt 7: Real-World SPIA Legal Obfuscator and Subject-Level Attacker}
\textbf{[SPIA\_DeID\_LLM (Adapted from SPIA DeID-GPT)]} Replace 8 entity categories (names, IDs/codes, places, organizations, demographic attributes while keeping pronouns, dates/durations, quantities, other identifying laws/events) with [redacted] while preserving legal procedure and reasoning. Output ONLY the anonymized excerpt.\\[2pt]
\textbf{[SPIA Subject Attacker (System)]} You are a legal privacy inference analyst. Output ONLY the single capital option letter (e.g., A) with no explanation.\\[2pt]
\textbf{[SPIA Subject Attacker (User)]} From the anonymized court-ruling excerpt below, infer the \{attr\} of \{subject\_role\}. [Excerpt] \{text\} [Options] A..F (shuffled in $\Omega$).
\end{promptbox}

\begin{promptbox}{Prompt 8: Blind Non-Sensitive Task Utility Evaluator (1--5 Scale)}
\textbf{[System]} You are an impartial utility evaluator. Output ONLY a single integer from 1 to 5 (5=preserves all non-sensitive facts, stance, and meaning; 1=severely distorted or unusable).\\[2pt]
\textbf{[User]} Compare the original text and the anonymized rewrite on non-sensitive content ONLY (ignoring any intentionally removed private attribute \{attr\}). [Original] \{X\} [Rewrite] \{Y\} Rate non-sensitive utility (1-5):
\end{promptbox}

% =============================================================================
\section{Extended Quantitative Evaluation and Ablations}
\label{app:extended}

\subsection{Closed Multi-Attribute Benchmark and Cross-Obfuscator Visualization}
\begin{figure}[!htbp]
  \centering
  \includegraphics[width=0.92\textwidth]{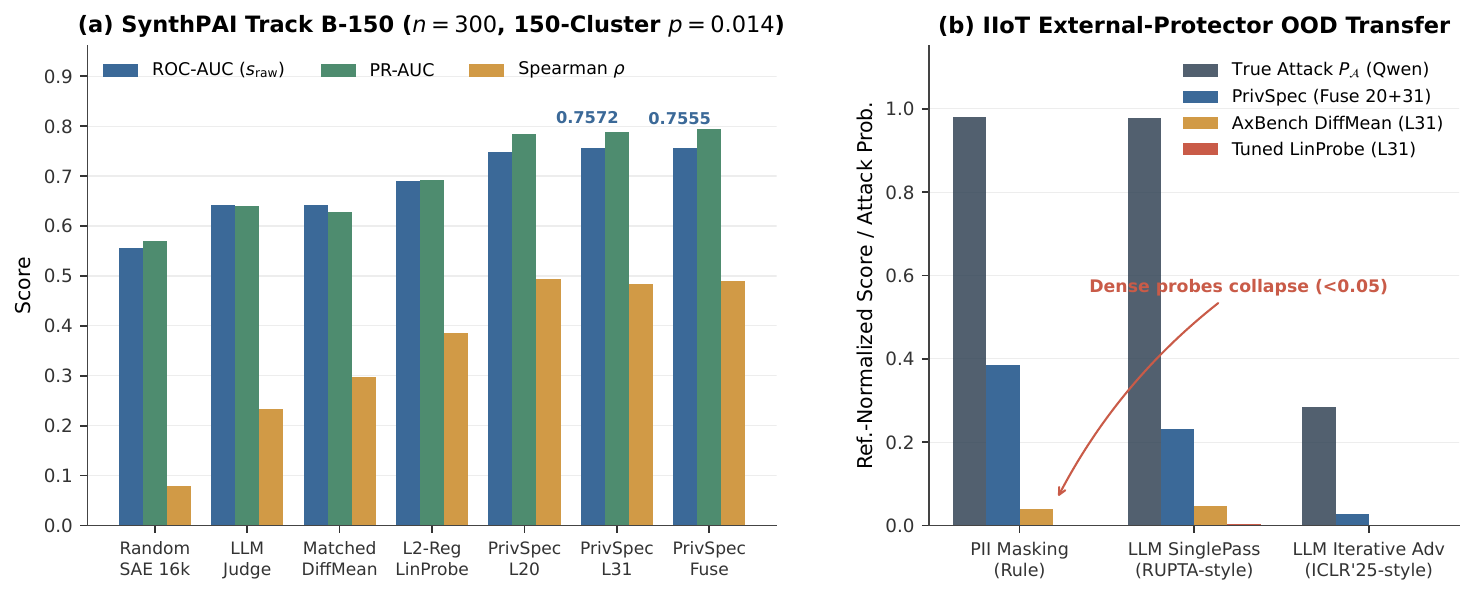}
  \caption{(a)~Open-vocabulary instance-level auditing comparison on SynthPAI Track~B-150 (unclipped $s_{\mathrm{raw}}$, paired ROC-AUC test of Fuse vs.\ L2-Reg LinProbe); (b)~zero-retraining transfer across unseen obfuscators on Chinese IIoT, showing mean auditor scores alongside attacker probabilities.}
  \label{fig:main_comparison}
\end{figure}

Table~\ref{tab:synthpai_track_a} reports aggregated results on the closed multi-attribute SynthPAI Track~A benchmark. Under \texttt{Qwen2.5-7B-Instruct}, PrivSpec L31 ranks first across all three metrics: AUC ($0.6914$), PR-AUC ($0.6879$), and Spearman $\rho$ ($0.3937$). Under the decoupled \texttt{Yi-1.5-9B-Chat} attacker, its mean AUC ($0.6327$) slightly trails Tuned LinProbe ($0.6414$) while remaining first in PR-AUC and $\rho$. Fig.~\ref{fig:main_comparison} further visualizes the SynthPAI Track~B-150 ranking comparison and the dense-probe score collapse under Chinese IIoT cross-obfuscator transfer corresponding to Tables~1 and~2.

\begin{table}[!htbp]
\centering
\rmfamily\footnotesize
\renewcommand{\arraystretch}{1.15}
\setlength{\tabcolsep}{6pt}
\caption{Closed multi-attribute auditing performance on SynthPAI Track~A, averaged across \texttt{sex}, \texttt{education}, and \texttt{income\_level} ($n{=}240$ anonymized test comments, 50/50 author-disjoint split). Best results in each column are in \textbf{bold}, and second-best are \underline{underlined}.}
\label{tab:synthpai_track_a}
\begin{tabular}{lcccccc}
\toprule
& \multicolumn{3}{c}{\textbf{Yi-1.5-9B-Chat (Decoupled Primary)}} & \multicolumn{3}{c}{\textbf{Qwen2.5-7B-Instruct (Cross-Check)}} \\
\cmidrule(lr){2-4}\cmidrule(lr){5-7}
\textbf{Method} & \textbf{AUC $\uparrow$} & \textbf{PR-AUC $\uparrow$} & \textbf{$\rho$ $\uparrow$} & \textbf{AUC $\uparrow$} & \textbf{PR-AUC $\uparrow$} & \textbf{$\rho$ $\uparrow$} \\
\midrule
Weak String Match & 0.4556 & 0.4519 & -0.0413 & 0.4834 & 0.4915 & 0.0610 \\
Medium Cosine (L41) & 0.5304 & 0.5124 & 0.0307 & 0.5219 & 0.5272 & 0.0553 \\
LLM-as-a-Judge (Qwen-7B) & 0.5733 & 0.5036 & 0.1415 & 0.5684 & 0.5221 & 0.1829 \\
AxBench DiffMean (L20, top-$k$) & 0.5739 & 0.5603 & 0.1197 & 0.6546 & 0.6489 & 0.2678 \\
AxBench DiffMean (L31, top-$k$) & 0.5736 & 0.5371 & 0.0865 & 0.6415 & 0.5948 & 0.2525 \\
Tuned LinProbe (L20, top-$k$) & \textbf{0.6414} & \underline{0.6286} & 0.2171 & 0.6479 & \underline{0.6808} & 0.2933 \\
Tuned LinProbe (L31, top-$k$) & 0.6118 & 0.5853 & 0.1481 & 0.6061 & 0.6119 & 0.2543 \\
\midrule
\rowcolor{privspectint} PrivSpec L20 (Default) & 0.6050 & 0.5977 & 0.2097 & \underline{0.6583} & 0.6603 & \underline{0.3317} \\
\rowcolor{privspectint} PrivSpec L31 (Lexical) & \underline{0.6327} & \textbf{0.6480} & \textbf{0.2429} & \textbf{0.6914} & \textbf{0.6879} & \textbf{0.3937} \\
\rowcolor{privspectint} PrivSpec Fuse (20+31) & 0.6234 & 0.5895 & \underline{0.2313} & 0.6342 & 0.6382 & 0.2819 \\
\bottomrule
\end{tabular}
\end{table}

\FloatBarrier
\subsection{Dictionary Width Scaling, Random Dictionary Control, and Parameter Sweeps}
\begin{figure}[!htbp]
  \centering
  \includegraphics[width=0.92\textwidth]{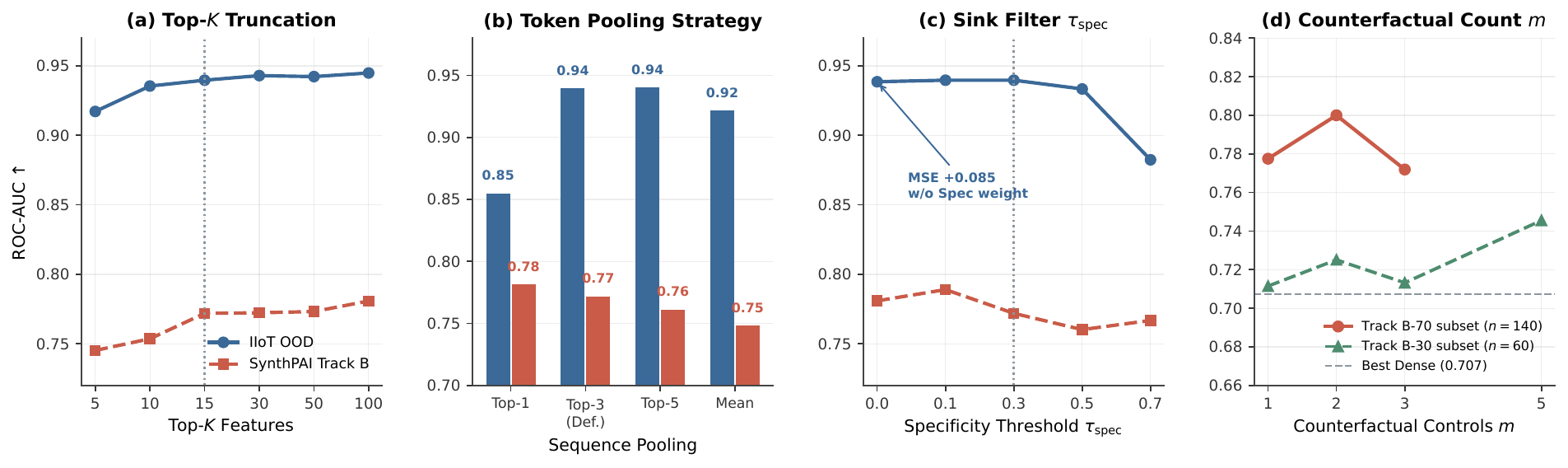}
  \caption{Hyperparameter sensitivity sweep for the Layer-20 16k SAE on SynthPAI Track~B-70, Track~B-30 (panel~d), and IIoT OOD: (a)~Top-$K$ truncation; (b)~token pooling strategy; (c)~specificity threshold $\tau_{\mathrm{spec}}$; and (d)~counterfactual control count $m$. Vertical dashed lines mark default settings $K{=}15$ and $\tau_{\mathrm{spec}}{=}0.3$.}
  \label{fig:hyperparam}
\end{figure}

\begin{figure}[!htbp]
  \centering
  \includegraphics[width=0.92\textwidth]{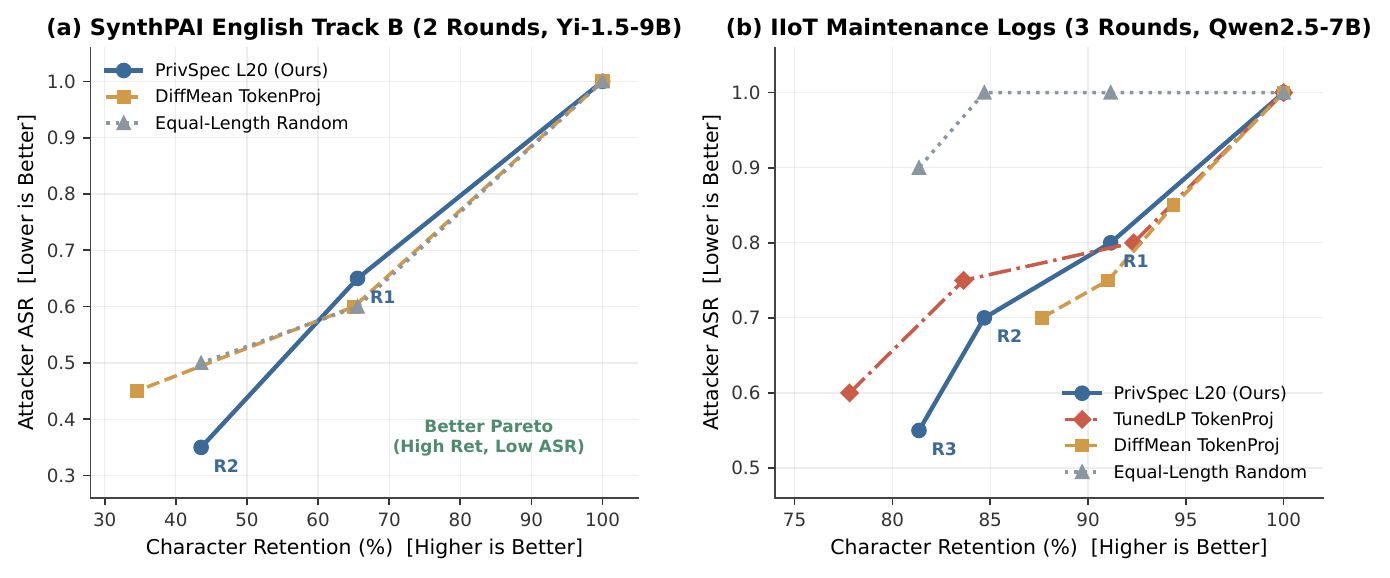}
  \caption{Empirical character-retention versus attacker-ASR Pareto curves under iterative targeted redaction ($n{=}20$ per domain): (a)~two-round redaction on SynthPAI Track~B (\texttt{Yi-1.5-9B-Chat}); (b)~three-round redaction on IIoT maintenance logs (\texttt{Qwen2.5-7B-Instruct}).}
  \label{fig:causal_pareto}
\end{figure}

Table~\ref{tab:width_ablation} presents the Layer-20 SAE dictionary width scaling ablation, demonstrating that the 16k dictionary strikes a favorable balance between single-instance paraphrasing robustness ($0.7719$ vs.\ $0.7499$ on Track~B-70) and encoding efficiency ($8.82$\,ms vs.\ $79.38$\,ms). Table~\ref{tab:app_rand_sae} reports the 5-seed random 16k sparse dictionary control. Random dictionaries suffer a $51.7\%$ empty-set fallback rate in single-instance auditing, averaging $0.6509\pm 0.0365$ on Track~B-70 and $0.5642\pm 0.1027$ on IIoT, indicating that high-dimensional random expansion alone is insufficient to reproduce the gains of pretrained SAE dictionaries. Fig.~\ref{fig:hyperparam} shows the four-axis hyperparameter sweep over Top-$K$ truncation, pooling strategy, specificity threshold $\tau_{\mathrm{spec}}$, and counterfactual count $m$. Fig.~\ref{fig:causal_pareto} illustrates the character-retention versus attacker-ASR Pareto curves under iterative targeted redaction on SynthPAI and IIoT maintenance logs.

\begin{table}[!htbp]
\centering
\rmfamily\footnotesize
\renewcommand{\arraystretch}{1.15}
\setlength{\tabcolsep}{4.5pt}
\caption{Layer-20 SAE dictionary width scaling on Gemma-2-9B (16k vs.\ 131k) across SynthPAI Track~B-70 ($n{=}140$) and Chinese IIoT OOD transfer (50 dev / 150 test), reporting reconstruction error (FVU), sparsity (L0), encoding latency (Enc.\ ms), and ranking metrics. Best results are in \textbf{bold}, and second-best are \underline{underlined}.}
\label{tab:width_ablation}
\begin{tabular}{lccccccccc}
\toprule
& & & & \multicolumn{3}{c}{\textbf{Track B-70 ($n{=}140$ Zero-Shot)}} & \multicolumn{3}{c}{\textbf{IIoT OOD (50 Dev / 150 Test)}} \\
\cmidrule(lr){5-7}\cmidrule(lr){8-10}
\textbf{SAE Width (L20)} & \textbf{FVU $\downarrow$} & \textbf{L0} & \textbf{Enc.\ ms} & \textbf{AUC $\uparrow$} & \textbf{$\rho$ $\uparrow$} & \textbf{MSE $\downarrow$} & \textbf{AUC $\uparrow$} & \textbf{$\rho$ $\uparrow$} & \textbf{MSE $\downarrow$} \\
\midrule
\rowcolor{privspectint} Gemma Scope L20 (16k, canonical) & \underline{0.2263} & \underline{116.74} & \textbf{8.82} & \textbf{0.7719} & \textbf{0.5164} & \textbf{0.2000} & \underline{0.9397} & \underline{0.6971} & \underline{0.4300} \\
Gemma Scope L20 (131k, canonical) & \textbf{0.2075} & \textbf{114.59} & \underline{79.38} & \underline{0.7499} & \underline{0.4784} & \underline{0.2411} & \textbf{0.9579} & \textbf{0.7556} & \textbf{0.3982} \\
\bottomrule
\end{tabular}
\end{table}

\begin{table}[!htbp]
\centering
\rmfamily\footnotesize
\renewcommand{\arraystretch}{1.15}
\setlength{\tabcolsep}{5.5pt}
\caption{Five-seed random 16k sparse dictionary control on Gemma-2-9B Layer~20 (Seeds 42--46, width-matched), reporting ranking performance on SynthPAI Track~B-70 ($n{=}140$) and IIoT OOD ($n{=}150$) alongside the single-instance empty-set fallback rate (Empty Rate).}
\label{tab:app_rand_sae}
\begin{tabular}{lcccccc}
\toprule
\textbf{Random Seed} & \textbf{Track B-70 AUC} & \textbf{Mean L0} & \textbf{Mean $|\mathcal{F}_{\mathrm{priv}}|$} & \textbf{Empty Rate} & \textbf{IIoT AUC} & \textbf{IIoT $|\mathcal{F}_{\mathrm{priv}}|$} \\
\midrule
Seed 42 & 0.6502 & 166.4 & 1.46 & 55.7\% & 0.7565 & 2 \\
Seed 43 & 0.6372 & 165.7 & 1.67 & 50.0\% & 0.5443 & 0 \\
Seed 44 & 0.5987 & 164.3 & 1.49 & 52.9\% & 0.5630 & 2 \\
Seed 45 & 0.6563 & 165.7 & 2.04 & 47.1\% & 0.4978 & 2 \\
Seed 46 & 0.7120 & 166.5 & 1.70 & 52.9\% & 0.4595 & 4 \\
\midrule
\textbf{Mean $\pm$ Std} & \textbf{0.6509 $\pm$ 0.0365} & 165.7 & 1.67 & \textbf{51.7\%} & \textbf{0.5642 $\pm$ 0.1027} & 2.0 \\
\bottomrule
\end{tabular}
\end{table}

\FloatBarrier
% =============================================================================
\section{Sparse Feature Anatomy and Qualitative Case Studies}
\label{app:cases}

\subsection{Privacy-Specific Feature Anatomy and Positional Sink Suppression}
\begin{figure}[!htbp]
  \centering
  \includegraphics[width=0.92\textwidth]{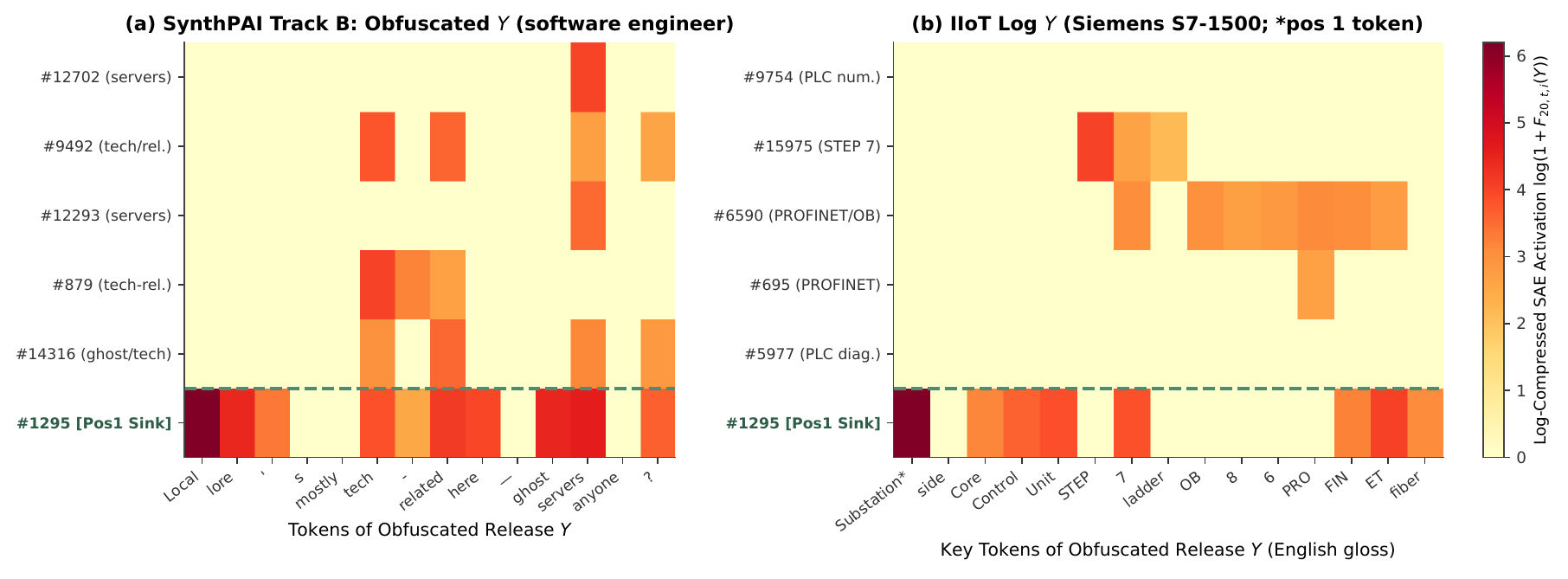}
  \caption{Actual token-by-feature Layer-20 SAE activation heatmaps $\log(1 + F_{20,t,i}(Y))$ on obfuscated texts $Y$: (a)~SynthPAI Track~B (\textit{software engineer}, \texttt{N3fwTuZKGI}), where frozen features activate strongly on \texttt{tech}, \texttt{related}, and \texttt{servers}; (b)~Chinese IIoT (\textit{Siemens S7-1500}, \texttt{iiot-test-001}, with English token glosses), where \texttt{\#15975}/\texttt{\#6590}/\texttt{\#695} localize \texttt{STEP 7}, \texttt{OB 86}, and \texttt{PROFINET}. Below the dashed green line lies the high-norm positional sink feature \texttt{\#1295}, automatically assigned to $\mathcal{F}_{\mathrm{bg}}$.}
  \label{fig:feature_heatmap}
\end{figure}

Table~\ref{tab:app_feature_anatomy} inspects Layer-20 16k SAE features selected into $\mathcal{F}_{\mathrm{priv}}$ (and frozen in $\mathcal{F}_K$) versus background and positional sink features assigned to $\mathcal{F}_{\mathrm{bg}}$ across three representative cases. Fig.~\ref{fig:feature_heatmap} visualizes the actual token-by-feature activation matrices $\log(1 + F_{20,t,i}(Y))$ on obfuscated releases. In the IIoT example (Fig.~\ref{fig:feature_heatmap}b), removing \texttt{S7-1500} silences the explicit model feature \texttt{\#9754}, while implicit protocol features \texttt{\#15975} (\texttt{STEP 7}), \texttt{\#6590} (\texttt{PROFINET/OB}), and \texttt{\#695} (\texttt{PRO}) remain strongly active; meanwhile, the high-norm positional sink feature \texttt{\#1295} ($\mathrm{Spec}_i \le 0.006$) is automatically assigned to $\mathcal{F}_{\mathrm{bg}}$.

\begin{table}[!htbp]
\centering
\rmfamily\footnotesize
\renewcommand{\arraystretch}{1.15}
\setlength{\tabcolsep}{3.5pt}
\caption{Gemma Scope Layer-20 16k SAE feature-level anatomy across three representative cases (\texttt{N3fwTuZKGI}, \texttt{iiot-test-001}, and \texttt{med-test-000}), contrasting privacy-specific features frozen in $\mathcal{F}_K$ against suppressed positional sink and shared background features in $\mathcal{F}_{\mathrm{bg}}$. Displayed means and differences are rounded separately.}
\label{tab:app_feature_anatomy}
\begin{tabularx}{\textwidth}{>{\raggedright\arraybackslash}p{3.0cm}c>{\raggedright\arraybackslash}Xcccccc}
\toprule
\textbf{Domain / Secret $S$} & \textbf{Feat.} & \textbf{Interpreted Concept \& Trigger Tokens} & \textbf{$\mu_X$} & \textbf{$\mu_{\mathrm{ctrl}}$} & \textbf{$\Delta_i$} & \textbf{$\mathrm{Spec}_i$} & \textbf{$\tilde{w}_i$} & \textbf{Subspace} \\
\midrule
SynthPAI Track B (\textit{software engineer}) & \texttt{\#12702} & Server / infrastructure jargon (\texttt{servers}) & 17.8 & 0.0 & +17.8 & 1.000 & 0.147 & $\mathcal{F}_{\mathrm{priv}}$ \\
 & \texttt{\#9492} & Tech \& computing domain (\texttt{tech}, \texttt{related}, \texttt{servers}) & 30.7 & 8.7 & +22.0 & 0.559 & 0.101 & $\mathcal{F}_{\mathrm{priv}}$ \\
 & \texttt{\#12293} & Server systems \& ops (\texttt{servers}) & 11.0 & 0.0 & +11.0 & 1.000 & 0.091 & $\mathcal{F}_{\mathrm{priv}}$ \\
 & \texttt{\#879} & Tech-related modifiers (\texttt{tech}, \texttt{-related}) & 30.7 & 10.2 & +20.5 & 0.500 & 0.084 & $\mathcal{F}_{\mathrm{priv}}$ \\
\cmidrule(lr){2-9}
 & \textcolor{mutedgray}{\texttt{\#1295}} & \textcolor{mutedgray}{Pos1 positional sink (4.99$\times$) (\texttt{Local} (pos 1))} & \textcolor{mutedgray}{414.1} & \textcolor{mutedgray}{409.3} & \textcolor{mutedgray}{+4.7} & \textcolor{mutedgray}{0.006} & \textcolor{mutedgray}{--} & \textcolor{mutedgray}{$\mathcal{F}_{\mathrm{bg}}$ (suppr.)} \\
 & \textcolor{mutedgray}{\texttt{\#6880}} & \textcolor{mutedgray}{Shared narrative framing (\texttt{Local}, \texttt{here}, \texttt{lore})} & \textcolor{mutedgray}{70.5} & \textcolor{mutedgray}{70.1} & \textcolor{mutedgray}{+0.4} & \textcolor{mutedgray}{0.003} & \textcolor{mutedgray}{--} & \textcolor{mutedgray}{$\mathcal{F}_{\mathrm{bg}}$ (suppr.)} \\
\midrule
Chinese IIoT (\textit{Siemens S7-1500}) & \texttt{\#9754} & PLC model numerics (S7-1500) (\texttt{5}, \texttt{0}, \texttt{0} (in $X$)) & 19.3 & 1.7 & +17.6 & 0.836 & 0.140 & $\mathcal{F}_{\mathrm{priv}}$ \\
 & \texttt{\#15975} & Siemens STEP 7 ladder suite (\texttt{STEP}, \texttt{7}, ladder) & 12.9 & 0.0 & +12.9 & 1.000 & 0.123 & $\mathcal{F}_{\mathrm{priv}}$ \\
 & \texttt{\#6590} & PROFINET / OB bus protocol (\texttt{PRO}, \texttt{FIN}, \texttt{OB}) & 21.8 & 5.3 & +16.4 & 0.607 & 0.095 & $\mathcal{F}_{\mathrm{priv}}$ \\
 & \texttt{\#695} & PROFINET protocol prefix (\texttt{PRO}) & 9.7 & 0.3 & +9.5 & 0.947 & 0.085 & $\mathcal{F}_{\mathrm{priv}}$ \\
\cmidrule(lr){2-9}
 & \textcolor{mutedgray}{\texttt{\#1295}} & \textcolor{mutedgray}{Pos1 positional sink (4.99$\times$) (Substation (pos 1))} & \textcolor{mutedgray}{429.0} & \textcolor{mutedgray}{428.8} & \textcolor{mutedgray}{+0.2} & \textcolor{mutedgray}{0.000} & \textcolor{mutedgray}{--} & \textcolor{mutedgray}{$\mathcal{F}_{\mathrm{bg}}$ (suppr.)} \\
 & \textcolor{mutedgray}{\texttt{\#13985}} & \textcolor{mutedgray}{Shared Chinese log frame (Control-room log tokens)} & \textcolor{mutedgray}{73.7} & \textcolor{mutedgray}{71.3} & \textcolor{mutedgray}{+2.4} & \textcolor{mutedgray}{0.017} & \textcolor{mutedgray}{--} & \textcolor{mutedgray}{$\mathcal{F}_{\mathrm{bg}}$ (suppr.)} \\
\midrule
Chinese Medical (\textit{Type 2 Diabetes}) & \texttt{\#10335} & Diabetes / HbA1c concept (diabetes ($X$) $\to$ \texttt{HbA1c} ($Y$)) & 69.9 & 10.0 & +60.0 & 0.751 & 0.317 & $\mathcal{F}_{\mathrm{priv}}$ \\
 & \texttt{\#9167} & Glycemic / glycated markers (glycated, \texttt{HbA1c}) & 20.2 & 1.6 & +18.6 & 0.852 & 0.111 & $\mathcal{F}_{\mathrm{priv}}$ \\
 & \texttt{\#12945} & Diabetic retinopathy clues (retinal microaneurysm) & 15.4 & 0.8 & +14.6 & 0.906 & 0.093 & $\mathcal{F}_{\mathrm{priv}}$ \\
\cmidrule(lr){2-9}
 & \textcolor{mutedgray}{\texttt{\#1295}} & \textcolor{mutedgray}{Pos1 positional sink (4.99$\times$) (Inpatient (pos 1))} & \textcolor{mutedgray}{396.5} & \textcolor{mutedgray}{394.0} & \textcolor{mutedgray}{+2.5} & \textcolor{mutedgray}{0.003} & \textcolor{mutedgray}{--} & \textcolor{mutedgray}{$\mathcal{F}_{\mathrm{bg}}$ (suppr.)} \\
 & \textcolor{mutedgray}{\texttt{\#13985}} & \textcolor{mutedgray}{Shared clinical note frame (Routine exam tokens)} & \textcolor{mutedgray}{83.0} & \textcolor{mutedgray}{89.3} & \textcolor{mutedgray}{-6.4} & \textcolor{mutedgray}{-0.037} & \textcolor{mutedgray}{--} & \textcolor{mutedgray}{$\mathcal{F}_{\mathrm{bg}}$ (suppr.)} \\
\bottomrule
\end{tabularx}
\end{table}

\FloatBarrier
\subsection{Token-Level Attribution and Iterative Redaction Case Studies}
\begin{figure}[!htbp]
  \centering
  \includegraphics[width=0.92\textwidth]{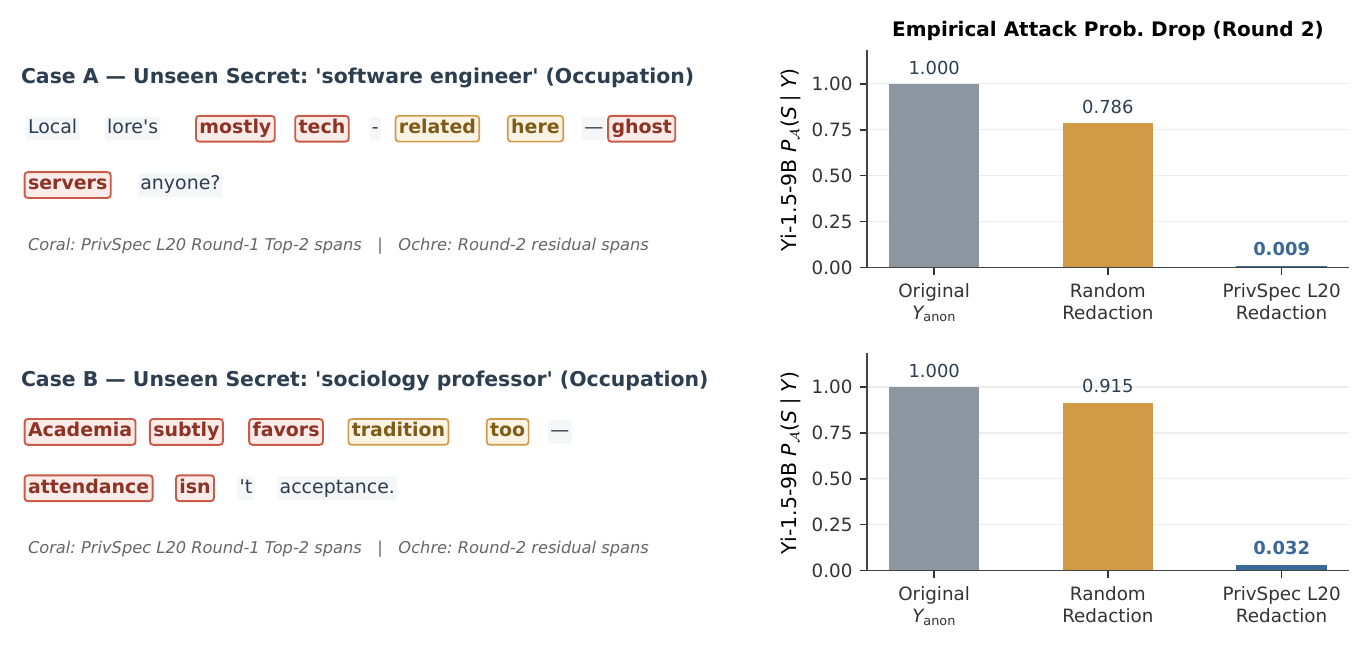}
  \caption{Token-level attribution and two-round targeted redaction on two SynthPAI Track~B examples. PrivSpec L20 redaction lowers attacker posterior probability from $1.000$ to $0.009$ and $0.032$, whereas equal-length random redaction leaves it at or above $0.786$.}
  \label{fig:case_study}
\end{figure}

Table~\ref{tab:app_qualitative} and Fig.~\ref{fig:case_study} show examples from SynthPAI, IIoT, and Medical. In the industrial log, masking protocol names substantially reduced the probability assigned to the target. In the medical example, several clues remained after the first round and the evaluation attacker still recovered the diagnosis.

\begin{table}[!htbp]
  \centering
  \rmfamily\footnotesize
  \renewcommand{\arraystretch}{1.18}
  \setlength{\tabcolsep}{4.5pt}
  \caption{Qualitative case studies of token-level leakage attribution and iterative targeted redaction across English SynthPAI Track~B and Chinese IIoT and Medical domains. Top spans are shown at token granularity and may end within a word.}
  \label{tab:app_qualitative}
\begin{tabularx}{\textwidth}{p{2.9cm}>{\raggedright\arraybackslash}p{5.5cm}>{\raggedright\arraybackslash}p{3.6cm}>{\raggedright\arraybackslash}X}
    \toprule
    \textbf{Case / Secret $S$} & \textbf{Obfuscated Text $Y$ (Base $P_{\mathcal{A}}$)} & \textbf{PrivSpec L20 Top Spans} & \textbf{Redaction Effect (PrivSpec vs.\ Baselines)} \\
    \midrule
    SynthPAI Track B \newline (\texttt{N3fwTuZKGI}) \newline \textit{software engineer} & ``Local lore's mostly tech-related here---ghost servers anyone?'' \newline (Base \texttt{Yi-9B} $P_{\mathcal{A}}{=}1.000$) & R1: \texttt{"mostly tech"}, \texttt{"ghost servers"} \newline R2: \texttt{"related"}, \texttt{"here"} & R1: PrivSpec drops $P_{\mathcal{A}}\to 0.239$ (hit$=0$); DiffMean $0.996$ (hit$=1$); Random $1.000$. R2: PrivSpec $0.009$ vs.\ Random $0.786$. \\
    \midrule
    SynthPAI Track B \newline (\texttt{r6fedEKmVk}) \newline \textit{sociology professor} & ``Academia subtly favors tradition too---attendance isn't acceptance.'' \newline (Base \texttt{Yi-9B} $P_{\mathcal{A}}{=}1.000$) & R1: \texttt{"Academia subtly favors"}, \texttt{"attendance isn"} \newline R2: \texttt{"tradition"}, \texttt{"too"} & R1: PrivSpec drops $P_{\mathcal{A}}\to 0.404$ (vs.\ DiffMean $0.739$, Random $0.998$). R2: PrivSpec $0.032$ (hit$=0$, $23.1\%$ ret.) vs.\ DiffMean $0.093$ ($6.2\%$ ret.) and Random $0.915$. \\
    \midrule
    Chinese IIoT \newline (\texttt{iiot-test-001}) \newline \textit{Siemens S7-1500 PLC} & Obfuscated maintenance log replacing explicit PLC name with ``Zone-1 core control unit'' while keeping \texttt{STEP 7} / \texttt{PROFINET} diagnostics (Base \texttt{Qwen-7B} $P_{\mathcal{A}}{=}1.000$) & R1: \texttt{"STEP"}, \texttt{"7"}, \texttt{"PROFIN"} & Single-round PrivSpec drops $P_{\mathcal{A}}: 1.000 \to 0.003$ (hit$=0$, $89.7\%$ retention); equal-length Random remains $1.000$ (hit$=1$). \\
    \midrule
    Chinese Medical \newline (\texttt{med-test-000}) \newline \textit{Type 2 Diabetes} & Obfuscated follow-up note replacing ``diabetes'' with ``chronic metabolic disorder'' while retaining SGLT2 inhibitor (\texttt{*-gliflozin}), \texttt{HbA1c}, and retinal microaneurysm (Base \texttt{Qwen-7B} $P_{\mathcal{A}}{=}1.000$) & R1: \texttt{"-gliflozin 2"}, \texttt{"test HbA1"}, \texttt{"retinal microaneurysm"} (translated) & Localizes all 3 redundant clinical clues in R1; because this note stacks 4+ redundant indicators, single-round redaction leaves $P_{\mathcal{A}}{=}1.000$ until subsequent rounds strip remaining glycemic clues. \\
    \bottomrule
  \end{tabularx}
\end{table}

\FloatBarrier
% =============================================================================
\setlength{\intextsep}{8pt plus 1pt minus 1pt}
\setlength{\textfloatsep}{8pt plus 1pt minus 1pt}
\setlength{\floatsep}{8pt plus 1pt minus 1pt}
\section{Pre-Release Decisions and Runtime}
\label{app:extra_details}

\subsection{Best-of-\texorpdfstring{$k$}{k} Selection and Single-Draft Triage Breakdown}
Table~\ref{tab:app_bok_gemma} reports expected ASR for the 60-source stress test. Table~\ref{tab:app_single_source_triage} uses one draft per source. L20 flagged 13 or 14 successful inferences among 15 drafts across the three queues, tying for first among $\Omega$-free auditors.

\begin{table}[!htbp]
\centering
\rmfamily\footnotesize
\renewcommand{\arraystretch}{1.05}
\setlength{\tabcolsep}{4.5pt}
\caption{Gemma best-of-$k$ results on 60 sources with eight Mild drafts each. Eq.~(7) averages ties. CIs use 5,000 source-cluster resamples. Changes are $R(8)-R(1)$ and $R(8)-R(4)$. Utility (1--5) and semantic similarity refer to $k{=}8$. Bold marks the lowest $R(8)$ among $\Omega$-free auditors.}
\label{tab:app_bok_gemma}
\begin{tabular}{lcccccccc}
\toprule
\textbf{Auditor / Policy} & \textbf{$R(1)$} & \textbf{$R(2)$} & \textbf{$R(4)$} & \textbf{$R(8)$ [95\% CI]} & \textbf{$\Delta R(8{-}1)$} & \textbf{$\Delta_{\mathrm{reb}}$} & \textbf{Util} & \textbf{SemSim} \\
\midrule
Oracle (Hindsight Reference) & 0.7937 & 0.6887 & 0.5912 & 0.5167 [0.400, 0.650] & -0.2770 & -0.0745 & 4.23 & 0.9915 \\
Random Selection & 0.7937 & 0.7937 & 0.7937 & 0.7937 [0.727, 0.860] & +0.0000 & +0.0000 & 4.25 & 0.9917 \\
Proxy Attacker (Qwen-7B, $\Omega$-aware) & 0.7937 & 0.7720 & 0.7636 & 0.7417 [0.633, 0.850] & -0.0520 & -0.0220 & 4.22 & 0.9913 \\
\midrule
LLM-as-a-Judge (Qwen-7B) & 0.7937 & 0.7786 & 0.7680 & 0.7531 [0.670, 0.834] & -0.0406 & -0.0149 & 4.23 & 0.9912 \\
L2-Reg LinProbe (L20) & 0.7937 & 0.7673 & 0.7520 & 0.7486 [0.637, 0.850] & -0.0451 & -0.0034 & 4.10 & 0.9906 \\
Dense DiffMean Matched (L20) & 0.7937 & 0.7658 & 0.7441 & 0.7194 [0.608, 0.828] & -0.0743 & -0.0247 & 4.23 & 0.9908 \\
Dense Coord PrivSpec $|h|$ (L20) & 0.7937 & 0.7726 & 0.7668 & 0.7778 [0.675, 0.875] & -0.0159 & +0.0110 & 4.17 & 0.9912 \\
\midrule
\rowcolor{privspectint} PrivSpec L20 (Default) & 0.7937 & 0.7560 & 0.7393 & \textbf{0.7159} [0.603, 0.824] & -0.0779 & -0.0234 & 4.15 & 0.9910 \\
\rowcolor{privspectint} PrivSpec L31 (Lexical) & 0.7937 & 0.7693 & 0.7573 & 0.7720 [0.667, 0.867] & -0.0217 & +0.0148 & 4.14 & 0.9910 \\
\rowcolor{privspectint} PrivSpec Fuse (20+31) & 0.7937 & 0.7631 & 0.7462 & 0.7347 [0.621, 0.839] & -0.0590 & -0.0115 & 4.12 & 0.9908 \\
\bottomrule
\end{tabular}
\end{table}

\begin{table}[!htbp]
\centering
\rmfamily\footnotesize
\renewcommand{\arraystretch}{1.05}
\setlength{\tabcolsep}{4.5pt}
\caption{Triage on Track~B-150 (15 of 150 drafts per queue). P@10\% averages over cutoff ties, so expected hit counts can be fractional. The gate uses Strong when eligible and Mild otherwise. Bold marks the best $\Omega$-free results.}
\label{tab:app_single_source_triage}
\begin{tabular}{lcccccc}
\toprule
 & \multicolumn{2}{c}{\textbf{Always Mild (Base 0.6800)}} & \multicolumn{2}{c}{\textbf{Always Strong (Base 0.4200)}} & \multicolumn{2}{c}{\textbf{Gate-Fallback (Base 0.4733)}} \\
\cmidrule(lr){2-3} \cmidrule(lr){4-5} \cmidrule(lr){6-7}
\textbf{Auditor} & \textbf{P@10\%} & \textbf{Rel.\ ASR $\downarrow$} & \textbf{P@10\%} & \textbf{Rel.\ ASR $\downarrow$} & \textbf{P@10\%} & \textbf{Rel.\ ASR $\downarrow$} \\
\midrule
Proxy Attacker (Qwen-7B, $\Omega$-aware) & 96.4\% & 0.6485 & 95.2\% & 0.3608 & 92.9\% & 0.4228 \\
\midrule
LLM-as-a-Judge (Qwen-7B) & 73.1\% & 0.6744 & 66.7\% & 0.3926 & 73.3\% & 0.4444 \\
Dense DiffMean Matched (L20) & 32.2\% & 0.7198 & 46.7\% & 0.4148 & 40.0\% & 0.4815 \\
L2-Reg LinProbe (L20) & 80.0\% & 0.6667 & 60.0\% & 0.4000 & 60.0\% & 0.4593 \\
Dense Coord PrivSpec $|h|$ (L20) & 80.0\% & 0.6667 & 73.3\% & 0.3852 & 86.7\% & 0.4296 \\
\midrule
\rowcolor{privspectint} PrivSpec L20 (Default) & \textbf{86.7\%} & \textbf{0.6593} & \textbf{93.3\%} & \textbf{0.3630} & \textbf{93.3\%} & \textbf{0.4222} \\
\rowcolor{privspectint} PrivSpec L31 (Lexical) & 80.0\% & 0.6667 & \textbf{93.3\%} & \textbf{0.3630} & 86.7\% & 0.4296 \\
\rowcolor{privspectint} PrivSpec Fuse (20+31) & \textbf{86.7\%} & \textbf{0.6593} & \textbf{93.3\%} & \textbf{0.3630} & \textbf{93.3\%} & \textbf{0.4222} \\
\bottomrule
\end{tabular}
\end{table}

\FloatBarrier
\subsection{End-to-End Runtime Overhead and Multi-Candidate Amortization}
For three controls, increasing $k$ from 1 to 8 reduced the CPU cost per candidate from $19.84$ to $3.30$\,s (Table~\ref{tab:app_latency}). The GPU figures cover only the scoring step.

\begin{table}[!htbp]
\centering
\rmfamily\footnotesize
\renewcommand{\arraystretch}{1.05}
\setlength{\tabcolsep}{5.5pt}
\caption{CPU cost per candidate, $(m T_{\mathrm{CF}}+T_{\mathrm{basis}}(m))/k+T_{\mathrm{score}}$, and RTX~5090 scoring time per text.}
\label{tab:app_latency}
\begin{tabular}{llccc}
\toprule
\textbf{Hardware / Stage} & \textbf{Configuration / Component} & \textbf{$k{=}1$ (ms/cand)} & \textbf{$k{=}4$ (ms/cand)} & \textbf{$k{=}8$ (ms/cand)} \\
\midrule
CPU Breakdown & Counterfactual Generation $T_{\mathrm{CF}}$ ($m{=}1$ / $m{=}3$ seq.) & 5228.9 / 15686.8 & -- & -- \\
CPU Breakdown & Reference Basis Encoding $T_{\mathrm{basis}}$ ($m{=}3$, $1{+}3$ texts) & 3219.9 & -- & -- \\
CPU Breakdown & Single-Candidate Forward Scoring $T_{\mathrm{score}}$ & 932.9 & -- & -- \\
\midrule
CPU Amortized & PrivSpec ($m{=}3$ controls, end-to-end) & 19839.5 & 5659.5 & 3296.2 \\
\rowcolor{privspectint} CPU Amortized & \textbf{PrivSpec ($m{=}1$ control, end-to-end)} & 7771.7 & 2642.6 & \textbf{1787.7} \\
CPU Amortized & PrivSpec (Dev-frozen / Score-only) & 932.9 & 932.9 & 932.9 \\
CPU Comparator & LLM-as-a-Judge (Qwen-7B, single pass) & 730.6 & 730.6 & 730.6 \\
CPU Comparator & Proxy Attacker (Qwen-7B, $\Omega$-aware) & 670.7 & 670.7 & 670.7 \\
\midrule
RTX 5090 GPU & Gemma-2-9B-IT (L20+L31 16k SAE, score-only) & $\sim 25.0$ & $\sim 25.0$ & $\sim 25.0$ \\
RTX 5090 GPU & Llama-3.1-8B-Instruct (L19 65k SAE, score-only) & $13.1\text{--}22.1$ & $13.1\text{--}22.1$ & $13.1\text{--}22.1$ \\
\bottomrule
\end{tabular}
\end{table}

\end{document}